\PassOptionsToPackage{unicode}{hyperref}
\PassOptionsToPackage{hyphens}{url}
\PassOptionsToPackage{dvipsnames,svgnames,x11names}{xcolor}

\documentclass[
12pt]{article}

\usepackage{amsmath,amssymb}
\usepackage{algorithm}
\usepackage{algpseudocode}
\usepackage{iftex}
\usepackage{amsthm}
  \usepackage[T1]{fontenc}
  \usepackage[utf8]{inputenc}
  \usepackage{textcomp}
\usepackage{lmodern}
\IfFileExists{upquote.sty}{\usepackage{upquote}}{}
\IfFileExists{microtype.sty}{%
  \usepackage[]{microtype}
  \UseMicrotypeSet[protrusion]{basicmath}
}{}
\makeatletter
\@ifundefined{KOMAClassName}{%
  \IfFileExists{parskip.sty}{%
    \usepackage{parskip}
  }{%
    \setlength{\parindent}{0pt}
    \setlength{\parskip}{6pt plus 2pt minus 1pt}}
}{%
  \KOMAoptions{parskip=half}}
\makeatother
\usepackage{xcolor}
\makeatletter
\ifx\paragraph\undefined\else
  \let\oldparagraph\paragraph
  \renewcommand{\paragraph}{
    \@ifstar
      \xxxParagraphStar
      \xxxParagraphNoStar
  }
  \newcommand{\xxxParagraphStar}[1]{\oldparagraph*{#1}\mbox{}}
  \newcommand{\xxxParagraphNoStar}[1]{\oldparagraph{#1}\mbox{}}
\fi
\ifx\subparagraph\undefined\else
  \let\oldsubparagraph\subparagraph
  \renewcommand{\subparagraph}{
    \@ifstar
      \xxxSubParagraphStar
      \xxxSubParagraphNoStar
  }
  \newcommand{\xxxSubParagraphStar}[1]{\oldsubparagraph*{#1}\mbox{}}
  \newcommand{\xxxSubParagraphNoStar}[1]{\oldsubparagraph{#1}\mbox{}}
\fi
\makeatother

\usepackage{longtable,booktabs,array}
\usepackage{calc}
\usepackage{etoolbox}
\makeatletter
\patchcmd\longtable{\par}{\if@noskipsec\mbox{}\fi\par}{}{}
\makeatother
\IfFileExists{footnotehyper.sty}{\usepackage{footnotehyper}}{\usepackage{footnote}}
\makesavenoteenv{longtable}
\usepackage{graphicx}
\makeatletter
\def\maxwidth{\ifdim\Gin@nat@width>\linewidth\linewidth\else\Gin@nat@width\fi}
\def\maxheight{\ifdim\Gin@nat@height>\textheight\textheight\else\Gin@nat@height\fi}
\makeatother
\setkeys{Gin}{width=\maxwidth,height=\maxheight,keepaspectratio}
\makeatletter
\def\fps@figure{htbp}
\makeatother

\makeatletter
\@ifpackageloaded{caption}{}{\usepackage{caption}}
\AtBeginDocument{%
\ifdefined\contentsname
  \renewcommand*\contentsname{Table of contents}
\else
  \newcommand\contentsname{Table of contents}
\fi
\ifdefined\listfigurename
  \renewcommand*\listfigurename{List of Figures}
\else
  \newcommand\listfigurename{List of Figures}
\fi
\ifdefined\listtablename
  \renewcommand*\listtablename{List of Tables}
\else
  \newcommand\listtablename{List of Tables}
\fi
\ifdefined\figurename
  \renewcommand*\figurename{Figure}
\else
  \newcommand\figurename{Figure}
\fi
\ifdefined\tablename
  \renewcommand*\tablename{Table}
\else
  \newcommand\tablename{Table}
\fi
}
\@ifpackageloaded{float}{}{\usepackage{float}}
\floatstyle{ruled}
\@ifundefined{c@chapter}{\newfloat{codelisting}{h}{lop}}{\newfloat{codelisting}{h}{lop}[chapter]}
\floatname{codelisting}{Listing}

\makeatother
\makeatletter
\@ifpackageloaded{caption}{}{\usepackage{caption}}
\@ifpackageloaded{subcaption}{}{\usepackage{subcaption}}
\makeatother

\usepackage[]{natbib}
\usepackage{hyperref}
\usepackage{bookmark}

\IfFileExists{xurl.sty}{\usepackage{xurl}}{}
\hypersetup{
  pdftitle={Unified bootstrap inference with high-dimensional weak instruments in time series},
  pdfauthor={Jiarong Ding; Kai Yang; Xu Guo},
  pdfkeywords={},
  colorlinks=true,
  linkcolor={blue},
  filecolor={Maroon},
  citecolor={Blue},
  urlcolor={Blue},
  pdfcreator={LaTeX}
}

\usepackage{mathtools}
\usepackage{bm}
\usepackage{tabularx}
\usepackage{enumitem}
\usepackage[section]{placeins}

\newtheoremstyle{plainroman}%
  {6pt}{6pt}{\itshape}{}%
  {\bfseries}{.}{0.5em}%
  {\thmname{#1}\thmnumber{ #2}\thmnote{\normalfont\space(#3)}}
\theoremstyle{plainroman}
\newtheorem{proposition}{Proposition}

\newtheorem{theorem}{Theorem}

\newcommand{\E}{\mathbb E}

\newcommand{\R}{\mathbb R}
\begin{document}

\def\spacingset#1{\renewcommand{\baselinestretch}%
{#1}\small\normalsize} \spacingset{1}

\renewcommand{\b}[1]{\boldsymbol{#1}}

\newtheorem{assumption}{Assumption}
\newtheorem{definition}[theorem]{Definition}
\newtheorem{remark}{Remark}

  \title{\Large\bfseries Unified bootstrap inference with\\high-dimensional weak instruments in time series}
   \author{Jiarong Ding$^1$, Kai Yang$^2$, and Xu Guo$^{1}$\thanks{
  Corresponding author: Xu Guo. Email address: xustat12@bnu.edu.cn.}
  	\\	{\footnotesize\itshape $^{1}$ School of Statistics, Beijing Normal University, Beijing, China}\\
    {\footnotesize\itshape $^{2}$ School of Mathematics and Statistics, Changchun University of Technology, Changchun, China}
  }
  \date{}
  \maketitle

\bigskip
\begin{abstract}
Instrumental variable (IV) methods are widely used to study structural macroeconomic relationships, but the availability of many instruments does not necessarily ensure strong identification. This paper studies weak-identification-robust inference for linear time-series IV models with potentially high-dimensional instruments. In time series, serial dependence complicates distributional approximations for test statistics, while partialling out exogenous controls using full-sample estimates introduces additional dependence. Furthermore, existing inference methods are often developed under either fixed- or growing-instrument asymptotics, making it difficult to choose an appropriate approximation when the number of instruments is moderate. We propose a Kernel Multiplier Sup-Score (KMSS) test that constructs control-adjusted influence scores to account for the estimation of exogenous controls and uses dependent Gaussian multipliers to capture serial dependence in approximating the joint distribution of studentized moment sums. We establish a unified asymptotic size guarantee for the same bootstrap procedure under both fixed and growing instrument dimensions, including settings with more instruments than observations. The theoretical validity also accommodates data-driven bandwidth selection, and we establish power consistency under a suitable signal condition. We illustrate the proposed method through Monte Carlo simulations and an application to the U.S. New Keynesian Phillips curve.
\end{abstract}

\noindent%

\newpage
\spacingset{1.8}

\section{Introduction}\label{section_1}

Macroeconomic analysis often focuses on a particular structural relationship, such as inflation dynamics or investment decisions, without specifying a complete model of the economy. Instrumental variable (IV) methods provide a natural framework for such limited-information inference by exploiting moment restrictions implied by structural equations, including the New Keynesian Phillips curve (NKPC) and Euler equations \citep{Mikusheva2021}. These restrictions may hold for a large set of predetermined variables and their lags, potentially yielding more instruments than observations. However, the availability of many instruments does not guarantee strong identification, as these instruments may provide limited information about the endogenous regressors.

Such weak identification can arise from features of the underlying economic environment. For example, in models of inflation dynamics, predetermined variables may have limited predictive power for future inflation, while effective stabilization policies can further reduce the variation available for identification \citep{Mavroeidis2004}. Similar identification difficulties arise in other macroeconomic settings: \citet{AscariHaqueMagnussonMavroeidis2024} find limited information about the parameters of the investment Euler equation under weak-identification-robust inference. Beyond instrument strength, empirical inference can also be sensitive to the choice of instruments. In NKPC estimation, \citet{mavroeidis2014empirical} document substantial uncertainty and sensitivity to specification choices. When numerous instruments are available, restricting attention to a small subset may discard useful identifying information, whereas selecting instruments based on their in-sample correlations with endogenous regressors can distort subsequent inference, even when weak-identification-robust tests are employed \citep{Mikusheva2021,Dovi2025}. These considerations motivate inference procedures that accommodate a large instrument set while remaining valid under weak identification.

Retaining a large set of instruments raises a further question of how to conduct inference across different instrument dimensions. Classical weak-identification-robust generalized method of moments (GMM) theory typically treats the number of moment conditions as fixed \citep{StockWright2000}, whereas many-instrument procedures are often developed under asymptotic regimes in which the instrument dimension grows with the sample size \citep{CruduMellaceSandor2021,MikushevaSun2022,DoviKockMavroeidis2024}. In practice, however, it may be difficult to assess which approximation is more accurate, particularly when the number of instruments is moderate relative to the sample size. This has motivated recent procedures that remain valid under both fixed- and growing-dimensional asymptotics for independent observations \citep{LimWangZhang2024,Navjeevan2026}. Such a unified approach is particularly appealing in macroeconomic applications, where the number of instruments can vary considerably with the choice of variables and lag lengths. Extending this approach to time series, however, also requires accounting for serial dependence and the estimation of exogenous controls.

Beyond the choice of asymptotic framework, correlations among instrument-specific scores also matter for inference. The time-series Sup Score test of \citet{Dovi2025} accommodates serial dependence through block self-normalization, but relies on marginal normal tail bounds and a Bonferroni correction to determine the critical value for the maximum statistic. As a result, the critical value increases with the number of instruments without accounting for correlations among their scores. This can lead to conservative inference when instruments contain overlapping information: adding a duplicate standardized score leaves the maximum unchanged but increases the Bonferroni threshold. Approximating the joint distribution of the studentized scores can account for such redundancy. Obtaining a valid joint approximation in time-series IV models, however, requires accommodating serial dependence and the estimation of exogenous control coefficients.

\subsection{Our contributions}\label{section_1.1}

We propose a Kernel Multiplier Sup-Score (KMSS) test for weak-identification-robust inference in linear time-series IV models with potentially high-dimensional instruments and a fixed number of exogenous controls. The test exploits moment restrictions under the null hypothesis rather than relying on the sampling distribution of an estimator of the structural parameter. To account for serial dependence and correlations across instruments, the test retains all instrument coordinates and employs a kernel-based dependent Gaussian multiplier bootstrap to approximate the joint distribution of their studentized moment sums, yielding a critical value that adapts to the dependence among instrument-specific scores rather than merely their number. The procedure does not require sparsity or factor-structure assumptions on the first stage.

A central challenge in constructing this test is accounting for the estimation of exogenous control coefficients. Estimating these coefficients using the full sample introduces dependence across residuals through shared estimation errors, which must be taken into account when approximating the distribution of the moment sums. We address this issue by deriving a population influence-score representation of the concentrated moments and controlling the errors introduced by replacing these scores with their estimated counterparts. In particular, residualizing both the instruments and the null-imposed outcome preserves the concentrated moment sums while revealing the covariance structure induced by control estimation. Building on the dependent-data Gaussian approximation of \citet{chang2024}, we establish the validity of feasible studentization and the proposed kernel multiplier bootstrap based on these estimated scores.

Our main theoretical result establishes asymptotically exact size for the same testing procedure under both fixed and growing instrument dimensions, including settings with more instruments than observations. This unified guarantee avoids the need to choose between fixed- and growing-dimensional asymptotic approximations. The theory also accommodates data-driven bandwidth selection within an admissible range, including a first-order autoregressive (AR(1)) plug-in rule based on \citet{andrews1991} and \citet{chang2024}. These results establish the validity of the implemented procedure with both estimated control coefficients and a data-driven bandwidth.

\subsection{Related literature}\label{section_1.2}

For independent observations, a substantial literature has developed inference methods that accommodate weak identification and many instruments. \citet{Belloni2012} develop sparse methods for constructing informative instruments and, separately, a Sup Score test that does not require first-stage sparsity. \citet{CruduMellaceSandor2021} and \citet{MikushevaSun2022} develop heteroskedasticity-robust jackknife Anderson--Rubin (AR) tests for many weak instruments. Subsequent developments include the jackknife Lagrange multiplier test of \citet{MatsushitaOtsu2024} and the ridge-regularized jackknife AR test of \citet{DoviKockMavroeidis2024}, with the latter accommodating more instruments than observations.
{To adapt to different signal configurations, \citet{ding2025inference} combine a diagonal-weighted jackknifed AR test with a bootstrap-calibrated Sup Score test.}
Along another line of research, \citet{LimWangZhang2024} propose a bootstrap AR test and \citet{Navjeevan2026} develops a jackknife K test, both providing validity under fixed and growing instrument dimensions. These developments substantially broaden the scope of weak-identification-robust inference, but their focus on independent observations leaves open the challenges arising from temporal dependence in time-series IV models.

For time-series IV models, several approaches have been developed to exploit large instrument sets while maintaining robustness to weak identification. \citet{kapetanios2016factor} develop factor-based identification-robust tests using principal components extracted from the instrument panel, while \citet{Mikusheva2021} studies sample splitting to construct informative instruments and conduct weak-identification-robust inference under temporal dependence. Rather than reducing the instrument dimension, \citet{Dovi2025} extends the Sup Score test to dependent data, using block self-normalization and an analytical critical value based on marginal normal tails. This approach accommodates high-dimensional weak instruments without imposing sparse or factor-based first-stage restrictions, but its calibration does not adapt to the joint dependence among instrument-specific scores, and its validity result with estimated controls requires a growing instrument dimension. Building on the coordinatewise testing approach, we develop a joint bootstrap calibration that accounts for temporal and cross-instrument dependence, with estimated controls and theoretical validity under both fixed and growing instrument dimensions.

The remainder of the paper is organized as follows. Section~\ref{section_2} introduces the proposed KMSS test and its bootstrap implementation. Section~\ref{section_3} presents the assumptions for fixed and growing instrument dimensions. Sections~\ref{section_4} and~\ref{section_5} establish asymptotic size validity and power consistency, respectively. Section~\ref{section_6} reports simulation studies, and Section~\ref{section_7} presents an empirical application to the U.S. NKPC. Section~\ref{section_8} concludes.
The separate appendix provides additional simulations under conditional heteroskedasticity, sensitivity analyses of the bandwidth interval, and theoretical proofs.

\textbf{Notation.} For a matrix $\mathbf M=(M_{jl})$, write
$\|\mathbf M\|_{\max}=\max_{j,l}|M_{jl}|$.
Let $\mathcal R^d$ denote the class of all axis-aligned rectangles in
$\mathbb R^d$.
For vectors, $\|\cdot\|_2$ denotes the Euclidean norm and
$\|\cdot\|_\infty$ the maximum norm.
For matrices, $\|\cdot\|_{\mathrm{op}}$ and $\|\cdot\|_{\mathrm F}$
denote the operator and Frobenius norms, respectively.
Let $\Phi$ denote the standard normal distribution function.
For a scalar random variable $X$, write
$
 \|X\|_{L^q}:=(\mathbb E|X|^q)^{1/q},
 \
 \|X\|_{\psi_1}
 :=\inf\{s>0:\mathbb E\exp(|X|/s)\le2\}.
$
Unless otherwise indicated,
$\sum_t$ denotes $\sum_{t=1}^T$.
Unsubscripted probability, expectation, and stochastic-order notation is understood under the law being considered;
subscripts $H_0$ and $A$ indicate the null and alternative laws, respectively.

\section{Methodology}\label{section_2}
We observe $(y_t,\mathbf x_t,\mathbf w_t,\mathbf z_t)$ for $t=1,\ldots,T$, where $y_t$ is the outcome, $\mathbf x_t\in\R^p$ contains potentially endogenous regressors, $\mathbf w_t\in\R^g$ contains exogenous controls, and $\mathbf z_t\in\R^{k_T}$ contains excluded instruments. We consider the linear IV model
\begin{equation}\label{model}
 y_t=\mathbf x_t^{\top}\bm\beta+\mathbf w_t^{\top}\bm\delta+\varepsilon_t,
\end{equation}
with moment restrictions $\E(\mathbf z_t\varepsilon_t)=0$ and $\E(\mathbf w_t\varepsilon_t)=0$ for $1\leq t\leq T$. All expectations used below exist as ordinary integrable moments. The dimensions $p\geq1$ and $g\geq1$ are fixed, whereas $k_T\geq1$ may be fixed or grow with $T$, possibly exceeding the sample size. All asymptotic assertions concern $T\to\infty$.

Our parameter of interest is $\bm\beta$, while $\bm\delta$ is treated as a nuisance parameter. For a given $\bm\beta_0\in\R^p$, we test $H_0:\bm\beta=\bm\beta_0$. Under the null hypothesis, the instrument exogeneity condition $\E(\mathbf z_t\varepsilon_t)=\mathbf 0$ implies
\[
\E\left[
\mathbf z_t\left(
y_t-\mathbf x_t^{\top}\bm\beta_0
-\mathbf w_t^{\top}\bm\delta
\right)\right]=\mathbf 0.
\]
These moment restrictions provide a basis for testing $H_0$ without relying on the sampling distribution of an estimator of $\bm\beta$, thereby allowing inference under weak identification.
The main challenge is to characterize the joint sampling variation of the resulting moment sums, accounting for both the estimation of control coefficients and serial dependence. To this end, we construct control-adjusted influence scores, estimate their covariance using a kernel-based approach, and employ dependent Gaussian multipliers to obtain a critical value for the maximum of their studentized sums.

\subsection{Control adjustment and influence scores}\label{section_2.1}

The moment restrictions under $H_0$ involve the unknown control coefficient $\bm\delta$. A natural first step is to estimate this nuisance parameter from the null-imposed outcome and form instrument-specific moment sums. However, using estimated control coefficients affects the sampling variation of these moments, particularly when the instruments are correlated with the controls. We therefore adjust both the null-imposed outcome and the instruments, as described below.

Let $\mathbf W\in\R^{T\times g}$ have $t$th row $\mathbf w_t^{\top}$ and set $\widehat{\mathbf Q}_T=T^{-1}\mathbf W^{\top}\mathbf W$. When $\widehat{\mathbf Q}_T$ is invertible, we estimate $\bm\delta$ under the null and project each instrument onto the controls. The resulting fitted residuals, scores, and moment sums are
\begin{equation}\label{estimate}
\begin{aligned}
 \widehat{\mathbf a}_j
  &=\widehat{\mathbf Q}_T^{-1}T^{-1}\sum_{t=1}^T\mathbf w_tz_{tj},
 &\widehat{\bm\delta}
  &=\widehat{\mathbf Q}_T^{-1}T^{-1}\sum_{t=1}^T\mathbf w_t(y_t-\mathbf x_t^{\top}\bm\beta_0),\\
 \widehat v_{tj}
  &=z_{tj}-\mathbf w_t^{\top}\widehat{\mathbf a}_j,
 &\widehat e_t
  &=y_t-\mathbf x_t^{\top}\bm\beta_0-\mathbf w_t^{\top}\widehat{\bm\delta},\\
 \widehat\psi_{tj}
  &=\widehat v_{tj}\widehat e_t,
 &U_{j,T}
  &=T^{-1/2}\sum_{t=1}^T\widehat\psi_{tj}.
\end{aligned}
\end{equation}

The additional projection of the instruments does not alter the observed moment sums. Indeed, when $\widehat{\mathbf Q}_T$ is invertible, the least-squares normal equations imply $\sum_{t=1}^T\mathbf w_t\widehat e_t=\mathbf 0$ and $\sum_{t=1}^T\mathbf w_t\widehat v_{tj}=\mathbf 0$. It follows that
\[
 U_{j,T}
 =T^{-1/2}\sum_{t=1}^T\widehat v_{tj}\widehat e_t
 =T^{-1/2}\sum_{t=1}^Tz_{tj}\widehat e_t.
\]
Although $z_{tj}\widehat e_t$ produces the same sum, it does not generally capture the correct covariance of that sum. To see why, under $H_0$ we can write
\[
 T^{-1/2}\sum_{t=1}^Tz_{tj}\widehat e_t
 =T^{-1/2}\sum_{t=1}^Tz_{tj}\varepsilon_t
 -\left(T^{-1}\sum_{t=1}^Tz_{tj}\mathbf w_t^{\top}\right)
  \sqrt T\,(\widehat{\bm\delta}-\bm\delta).
\]
The second term captures the effect of estimating $\bm\delta$. It need not be negligible even when $\widehat{\bm\delta}$ is root-$T$ consistent, because the sample association between an instrument and the controls need not vanish. Thus, equality of the full-sample sums does not imply that the unadjusted products $z_{tj}\widehat e_t$ are appropriate for estimating their sampling covariance.

To identify the leading sampling variation, we consider the population counterpart of the instrument projection. Allowing the projection moments to vary over time, define
\begin{equation}\label{sample_projections}
 \mathbf Q_T=\frac1T\sum_{t=1}^T\E(\mathbf w_t\mathbf w_t^{\top}),\quad
 \mathbf a_{j,T}=\mathbf Q_T^{-1}\frac1T\sum_{t=1}^T\E(\mathbf w_tz_{tj}),\quad
 v_{tj}=z_{tj}-\mathbf w_t^{\top}\mathbf a_{j,T}.
\end{equation}
By construction, $\mathbf a_{j,T}$ satisfies the time-averaged orthogonality condition
\[
 \frac1T\sum_{t=1}^T\E(\mathbf w_tv_{tj})=\mathbf 0,
\]
without requiring the projection moments to be identical across dates. Using these residualized instruments, define the population influence scores and the covariance of their sums by $\psi_{tj}=v_{tj}\varepsilon_t,\
 \bm\psi_t=(\psi_{t1},\ldots,\psi_{tk_T})^{\top},\
 \mathbf S_T=T^{-1/2}\sum_{t=1}^T\bm\psi_t,\
 \bm\Omega_T=\operatorname{Var}(\mathbf S_T).
$
Here $S_{T,j}$ denotes the $j$th coordinate of $\mathbf S_T$ and $\sigma_{j,T}^2=\Omega_{T,jj}$. Since both the instruments and the controls are orthogonal to $\varepsilon_t$ under $H_0$, the moment restrictions imply $\E(\bm\psi_t)=\mathbf 0$ at each date. We use the finite-sample covariance $\bm\Omega_T$ as the target of estimation, without requiring convergence to a fixed covariance matrix.

These scores isolate the first-order effect of control estimation. In particular, under $H_0$ and on the invertibility event, the observed moment sum admits the exact decomposition
\[
\begin{aligned}
 U_{j,T}
 &=S_{T,j}
  -(\widehat{\mathbf a}_j-\mathbf a_{j,T})^{\top}
    T^{-1/2}\sum_{t=1}^T\mathbf w_t\varepsilon_t\\
 &=S_{T,j}
  -\sqrt T\,(\widehat{\mathbf a}_j-\mathbf a_{j,T})^{\top}
    \widehat{\mathbf Q}_T(\widehat{\bm\delta}-\bm\delta).
\end{aligned}
\]
The leading term $S_{T,j}$ is a sum of population influence scores, while the remainder involves the product of the two projection estimation errors. This decomposition explains why it is the covariance of $\psi_{tj}=v_{tj}\varepsilon_t$, rather than that of $z_{tj}\varepsilon_t$, that governs the first-order behavior of the concentrated moments. It also explains the choice of fitted scores for covariance estimation: although $\widehat v_{tj}\widehat e_t$ and $z_{tj}\widehat e_t$ have identical full-sample sums, their lagged products generally differ. We therefore use $\widehat\psi_{tj}=\widehat v_{tj}\widehat e_t$ as the observable counterpart of $\psi_{tj}$. Proposition~\ref{proposition_1} establishes the required approximation between the fitted and population quantities.

\subsection{Kernel covariance and test statistic}\label{section_2.2}

The fitted scores in~\eqref{estimate} provides the basis for characterizing the joint distribution of the moment sums. Serial dependence affects their covariance through lagged score products, while correlations across instruments play an important role in determining the distribution of their maximum. We therefore estimate the full covariance matrix of the moment sums and use it both to studentize the observed statistic and to construct its Gaussian reference distribution.

To account for serial dependence, we employ the quadratic-spectral (QS) kernel, whose positive-semidefinite weighting matrix allows the resulting covariance estimate to be used for both studentization and the Gaussian multiplier bootstrap. The kernel is defined as
\[
 K(x)=\frac{3\{\sin(a_Kx)-a_Kx\cos(a_Kx)\}}{(a_Kx)^3},
 \quad x\ne0,\qquad K(0)=1,\qquad a_K=\frac{6\pi}{5}.
\]
For a common bandwidth $b>0$, let $\bm\Theta(b)$ denote the $T\times T$ matrix with entries $\Theta_{ts}(b)=K\{(t-s)/b\}$. The covariance matrix of $\mathbf S_T$ is then estimated by
\[
 \widehat{\bm\Omega}_T(b)
 =\frac1T\widehat{\bm\Psi}_c^{\top}\bm\Theta(b)\widehat{\bm\Psi}_c,
 \qquad
 \widehat\sigma_j^2(b)=\widehat\Omega_{T,jj}(b),
\]
where $\widehat{\bm\Psi}_c\in\R^{T\times k_T}$ has $t$th row $(\widehat{\bm\psi}_t-\widehat{\bm\psi})^{\top}$, with $\widehat{\bm\psi}_t=(\widehat\psi_{t1},\ldots,\widehat\psi_{tk_T})^{\top}$ and $\widehat{\bm\psi}=T^{-1}\sum_{t=1}^T\widehat{\bm\psi}_t$. The diagonal entries provide variance estimates for individual moment sums, while the off-diagonal entries capture their cross-instrument dependence. Using these variance estimates, we construct the KMSS statistic as:
\[
 \widehat Q_T(b)
 =\max_{j:\widehat\sigma_j(b)>0}\frac{|U_{j,T}|}{\widehat\sigma_j(b)}.
\]

We approximate the joint distribution of the studentized moment sums using a kernel-based dependent Gaussian multiplier bootstrap. Let $\mathcal D_T=\sigma\{(y_t,\mathbf x_t,\mathbf w_t,\mathbf z_t):1\le t\le T\}$ denote the observed-data sigma-field. Conditional on $\mathcal D_T$, draw $\bm\xi\sim N(\mathbf 0,\bm\Theta(b))$ and define
\begin{equation}\label{eq:kmss_multiplier}
 \mathbf G_T^*(b)
 =T^{-1/2}\widehat{\bm\Psi}_c^{\top}\bm\xi,
 \qquad
 Q_T^*(b)
 =\max_{j:\widehat\sigma_j(b)>0}
   \frac{|G_{T,j}^*(b)|}{\widehat\sigma_j(b)},
\end{equation}
where $G_{T,j}^*(b)$ denotes the $j$th coordinate of $\mathbf G_T^*(b)$. By construction, the conditional covariance of the Gaussian multiplier vector coincides with the estimated covariance of the moment sums:
$
 \operatorname{Cov}\{\mathbf G_T^*(b)\mid\mathcal D_T\}
 =T^{-1}\widehat{\bm\Psi}_c^{\top}\bm\Theta(b)\widehat{\bm\Psi}_c
 =\widehat{\bm\Omega}_T(b).
$
The kernel covariance of the multipliers accounts for serial dependence, while using the same multiplier vector across instruments preserves their estimated cross-sectional dependence. The resulting Gaussian approximation therefore incorporates both sources of dependence, using the same covariance estimate as that employed for studentization. The procedure does not require inversion of a $k_T\times k_T$ covariance matrix and remains applicable when $k_T>T$.

We use the conditional distribution of $Q_T^*(b)$ to determine the critical value. For $v\in(0,1)$, define
\[
 F_{T,b}^*(x):=\Pr\{Q_T^*(b)\le x\mid\mathcal D_T\},
 \qquad
 \widehat q_v(b):=\inf\{x\in\R:F_{T,b}^*(x)\ge v\}.
\]
For a nominal significance level $\alpha\in(0,1)$, the critical value is $\widehat q_{1-\alpha}(b)$. To accommodate data-driven bandwidth selection, let $\mathcal B_T=[b_{-,T},b_{+,T}]$ be a deterministic admissible bandwidth interval and define
$
 \mathfrak B_T
 :=\bigl\{\widehat b_T:\widehat b_T\text{ is }\mathcal D_T\text{-measurable and }
 \widehat b_T\in\mathcal B_T\text{ almost surely}\bigr\}.
$
The KMSS test rejects $H_0$ when
\begin{equation}\label{eq:kmss_rejection}
 \widehat Q_T(\widehat b_T)
 >\widehat q_{1-\alpha}(\widehat b_T),
 \qquad \widehat b_T\in\mathfrak B_T.
\end{equation}
We adopt the following conventions for degenerate samples. If $\widehat{\mathbf Q}_T$ is singular, the test does not reject $H_0$ and the fitted scores are set to zero. For $J_T(b)=\{j\le k_T:\widehat\sigma_j(b)>0\}$, set $\widehat Q_T(b)=Q_T^*(b)=0$ when $J_T(b)$ is empty.

The joint critical value admits a useful comparison with the Bonferroni threshold. For each $j\in J_T(b)$, the standardized bootstrap coordinate satisfies $G_{T,j}^*(b)/\widehat\sigma_j(b)\mid\mathcal D_T\sim N(0,1)$. Applying the union bound yields
\[
 \widehat q_{1-\alpha}(b)\le c^{\mathrm{Bon}}_{T,\alpha},
 \qquad
 c^{\mathrm{Bon}}_{T,\alpha}
 :=\Phi^{-1}\!\left(1-\frac{\alpha}{2k_T}\right).
\]
For example, when the standardized bootstrap coordinates are identical up to sign, the joint critical value reduces to $\widehat q_{1-\alpha}(b)=\Phi^{-1}(1-\alpha/2)$, regardless of the number of repeated coordinates, whereas the Bonferroni threshold increases with $k_T$. This illustrates how the joint approximation accounts for dependence among instrument-specific scores. The upper bound $c^{\mathrm{Bon}}_{T,\alpha}$ also plays a role in the power analysis of Theorem~\ref{theorem_2}.

\subsection{Bandwidth selection}\label{section_2.3}

The bandwidth controls the contribution of lagged score products to the kernel covariance estimator, which determines both the studentized statistic and its bootstrap critical value. For each null value $\bm\beta_0$, we select a common QS bandwidth using an AR(1) plug-in rule based on \citet{andrews1991,chang2024}. We apply this rule to standardized fitted scores to ensure invariance to coordinatewise rescaling of the instruments.

Let $\overline{\widehat\psi}_{T,j}=T^{-1}\sum_{t=1}^T\widehat\psi_{tj}$ and $d_j^2=T^{-1}\sum_{t=1}^T(\widehat\psi_{tj}-\overline{\widehat\psi}_{T,j})^2$. Define $\mathcal I_T=\{j\le k_T:d_j>0\}$ and $h_{tj}=(\widehat\psi_{tj}-\overline{\widehat\psi}_{T,j})/d_j$ for $j\in\mathcal I_T$. For each $j\in\mathcal I_T$, estimate the AR(1) working coefficient and innovation variance by
\[
 \widehat\rho_j
 =\frac{\sum_{t=2}^T h_{tj}h_{t-1,j}}{\sum_{t=1}^T h_{tj}^2},
 \qquad
 \widehat\tau_j^2
 =\frac1{T-1}\sum_{t=2}^T(h_{tj}-\widehat\rho_jh_{t-1,j})^2.
\]
These estimates are then combined to obtain the plug-in bandwidth. When $\mathcal I_T$ is nonempty and the plug-in ratio is well defined, let
\begin{equation*}\label{eq:qs_bandwidth_pilot}
 \widehat A^2
 =\frac{\sum_{j\in\mathcal I_T}
          4\widehat\rho_j^2\widehat\tau_j^4(1-\widehat\rho_j)^{-8}}
        {\sum_{j\in\mathcal I_T}
          \widehat\tau_j^4(1-\widehat\rho_j)^{-4}},
 \qquad
 \widetilde b_T=1.3221(T\widehat A^2)^{1/5}.
\end{equation*}

To ensure that the selected bandwidth lies within the range covered by our asymptotic theory, we consider the deterministic interval
$
 \mathcal B_T=[b_{-,T},b_{+,T}],\
 b_{-,T}=\max\{1,T^{1/5}/2\},\
 b_{+,T}=\min\{T/2,2T^{1/5}\},\ T\ge3,
$
and define the final bandwidth as
\begin{equation}\label{eq:implemented_bandwidth}
 \widehat b_T
 =\max\{b_{-,T},\min(b_{+,T},\widetilde b_T)\}.
\end{equation}
The plug-in rule adapts to the estimated serial dependence, while truncation ensures that $\widehat b_T\in\mathcal B_T$. Both interval endpoints are of order $T^{1/5}$ and satisfy the bandwidth conditions for the fixed- and growing-dimensional regimes in Section~\ref{section_3}. Theorem~\ref{theorem_1} therefore establishes the validity of this data-driven bandwidth selection without requiring convergence to a particular optimal bandwidth. Sensitivity to the interval endpoints is examined in Appendix~C.

\paragraph*{Implementation.}
In practice, we approximate the conditional bootstrap quantile using $B_T$ independent multiplier draws, conditional on the observed data, with the fitted scores and selected bandwidth held fixed. Let $Q_{T,r}^*(\widehat b_T)$, $r=1,\ldots,B_T$, denote the resulting bootstrap statistics. Their empirical distribution function and $(1-\alpha)$ quantile are defined by
\[
 \widehat F_{T,\widehat b_T}^{(B_T)}(x)
 :=\frac1{B_T}\sum_{r=1}^{B_T}
  \mathbf 1\{Q_{T,r}^*(\widehat b_T)\le x\},
 \qquad
 \widehat q_{1-\alpha}^{(B_T)}(\widehat b_T)
 :=\inf\bigl\{x\in\R:\widehat F_{T,\widehat b_T}^{(B_T)}(x)\ge1-\alpha\bigr\}.
\]
The implemented KMSS test rejects $H_0$ when
\[
 \widehat Q_T(\widehat b_T)
 >\widehat q_{1-\alpha}^{(B_T)}(\widehat b_T),
\]
replacing the conditional quantile in~\eqref{eq:kmss_rejection} with its empirical counterpart. Inverting this test yields the joint confidence set
\[
 \widehat{\mathcal C}_{1-\alpha}
 :=\bigl\{\bm\beta_0\in\R^p:
 \widehat Q_T(\widehat b_T)
 \le\widehat q_{1-\alpha}^{(B_T)}(\widehat b_T)\bigr\},
\]
where all quantities depending on the null value are recomputed for each candidate $\bm\beta_0$. Theorem~\ref{theorem_1} also establishes validity with empirical bootstrap quantiles when $B_T\to\infty$ and the multiplier draws are generated after bandwidth selection. The complete procedure is summarized in Algorithm~\ref{alg:kmss}.

\begin{algorithm}[H]
\caption{Kernel Multiplier Sup-Score (KMSS) test}
\label{alg:kmss}
\small
\begin{algorithmic}[1]
\Require Data $(y_t,\mathbf x_t,\mathbf w_t,\mathbf z_t)_{t=1}^T$; null value $\bm\beta_0$; level $\alpha$; bootstrap size $B_T$.

\State Compute $\widehat\psi_{tj}$ and $U_{j,T}$ by \eqref{estimate}.
\State Select $\widehat b_T$ by \eqref{eq:implemented_bandwidth}.
\State Compute $\widehat{\bm\Omega}_T(\widehat b_T)$ and $\widehat Q_T(\widehat b_T)$.
\State Generate $B_T$ conditionally independent bootstrap statistics $Q_{T,r}^*(\widehat b_T)$ by \eqref{eq:kmss_multiplier}.
\State Reject $H_0$ if $\widehat Q_T(\widehat b_T)>\widehat q_{1-\alpha}^{(B_T)}(\widehat b_T)$; otherwise, do not reject.
\end{algorithmic}
\end{algorithm}

\section{Assumptions}\label{section_3}

\subsection{Assumptions for a diverging instrument dictionary}\label{section_3.1}

\begin{assumption}\label{assumption_S}
For fixed $0<\nu\leq1$ and positive constants $C,c,c_\sigma$,
\begin{equation*}
\sup_{T\ge1}\max_{t\le T}\max_{j\le k_T}
\Pr(|\psi_{tj}|>x)
\le Ce^{-cx},
\quad
\sup_{T\ge1}\alpha_{\psi,T}(h)
\le Ce^{-ch^\nu},
\end{equation*}
and
$
\inf_{T\ge1}\min_{j\le k_T}\sigma_{j,T}^2
\ge c_\sigma.
$
Here
$
 \alpha_{\psi,T}(h)=\sup_s\sup_{A\in\sigma(\bm\psi_t:t\leq s),\,B\in\sigma(\bm\psi_t:t\geq s+h)}
 |\Pr(A\cap B)-\Pr(A)\Pr(B)|
$
is the mixing coefficient of the full
score-vector process.
\end{assumption}

{Assumption~\ref{assumption_S} imposes uniformly sub-exponential tails on the individual coordinates of the population residualized scores, stretched-exponential $\alpha$-mixing of the score vector, and a uniform lower bound on the variances of the normalized score sums.
These conditions are similar to Conditions~1--3 of \cite{chang2024}. Related tail and mixing conditions are employed in high-dimensional IV regression \citep{gold2020inference} and moment-restriction models with dependent data \citep{chang2015high}, respectively. The mixing condition restricts temporal dependence rather than contemporaneous correlations across score coordinates.}

The conditions differ from those in \cite{Dovi2025}. For known nuisance coefficients, their analysis requires uniformly bounded fifth moments, blockwise nondegeneracy, and coordinatewise geometric $\beta$-mixing of the score process. When nuisance coefficients are estimated, the
analysis imposes additional assumptions including sub-Gaussian structural errors and almost-sure boundedness of the controls and instruments.
Our framework instead imposes tail and dependence conditions on the residualized scores, together with regularity conditions on the nuisance-projection products, thereby allowing for unbounded instruments and controls.

\begin{assumption}\label{assumption_N}
Let $\nu\in(0,1]$ be the exponent specified in Assumption~\ref{assumption_S}. The following conditions hold.
\begin{enumerate}
    \item[(i)] The population moments defining $\mathbf Q_T$ and
    $\{\mathbf a_{j,T}\}_{j\le k_T}$ exist, and
    $
        \lambda_{\min}(\mathbf Q_T)\ge c_Q>0
    $
    uniformly in $T$.
\item[(ii)] Let
$
\mathcal H_T
:=
\bigl\{
\{w_{tr}w_{ts}\}_{t=1}^T:
1\le r,s\le g
\bigr\}
\cup
\bigl\{
\{w_{tr}\varepsilon_t\}_{t=1}^T:
1\le r\le g
\bigr\}.
$
For each scalar process
$\{H_t\}_{t=1}^T\in\mathcal H_T$,
let $\alpha_{H,T}(h)$ denote its
$\alpha$-mixing coefficient.
For some fixed $q>2$ and $C_H>0$,
\[
\sup_{T\ge1}
\max_{\{H_t\}\in\mathcal H_T}
\max_{t\le T}
\|H_t\|_{L^q}
\le C_H,
\quad
\sup_{T\ge1}
\max_{\{H_t\}\in\mathcal H_T}
\sum_{h=1}^{T-1}
\alpha_{H,T}(h)^{1-2/q}
\le C_H.
\]
    \item[(iii)] For each $r\le g$ and $j\le k_T$, let
    $\alpha^{(wv)}_{rj,T}(h)$ denote the $\alpha$-mixing coefficient
    of the scalar process $\{w_{tr}v_{tj}\}_{t=1}^T$.
    For some constants $C_{wv},c_{wv}>0$,
    \[
        \sup_{T\ge1}
        \max_{\substack{t\le T,\,r\le g\\ j\le k_T}}
        \|w_{tr}v_{tj}\|_{\psi_1}
        \le C_{wv},
    \]
    and
    $
        \sup_{T\ge1}
        \max_{{r\le g,\ j\le k_T}}
        \alpha^{(wv)}_{rj,T}(h)
        \le
        C_{wv}e^{-c_{wv}h^\nu},
        \ h\ge1.
    $
\end{enumerate}
\end{assumption}

{Assumption~\ref{assumption_N} provides regularity conditions for estimating the nuisance parameters involved in control residualization. Part~(i) requires the population control Gram matrix to be uniformly nonsingular.
Part~(ii) imposes finite moments and summable temporal dependence on the fixed-dimensional products entering the estimation of $\mathbf Q_T$ and $\boldsymbol\delta$. Related moment and dependence conditions are employed in high-dimensional time-series IV regression \citep{babii2022high}.
Parts~(i) and (ii) serve a similar purpose to Assumption~2(ii) of \cite{Dovi2025}, ensuring the root-$T$ consistency of $\widehat{\boldsymbol\delta}$ under the null.
Part~(iii) imposes uniform sub-exponential tails and stretched-exponential $\alpha$-mixing on the products $\{w_{tr}v_{tj}:r\le g,\,j\le k_T\}$, and it requires only coordinatewise mixing.
Similar tail and mixing conditions are used by \cite{fan2011high} to control uniform projection estimation errors in high-dimensional factor models.
These conditions ensure uniform concentration over the growing instrument dictionary, thereby controlling the projection estimation errors and their contribution to the fitted-score covariance estimator.}

Define $L_T=\log(2k_TT)$ and $\ell_T=\log(2k_T)$.
Define $ a_T=\sqrt{{L_T}/{T}}+
       {L_T^{\,2+1/\nu}}/{T},$
\[
D_T=b_{-,T}^{-2}
 +b_{+,T}^{3/2}\sqrt{{L_T}/{T}}
 +\left\{b_{+,T}^{2}L_T^{\,3+1/\nu}\log(eT)\right\}/{T},\quad
 \Gamma_T=T^{-1/9}\{L_T^{(1+2\nu)/(3\nu)}+L_T^{7/6}\}.
\]

\begin{assumption}\label{assumption_G}
The bandwidth interval and instrument dimension satisfy
\begin{equation*}
 1\leq b_{-,T}\leq b_{+,T}\leq T/2,\qquad
 L_T^{3-\nu}=o(T^{\nu/3}),\qquad
 \Gamma_T\to0,\qquad D_T\ell_T^2\to0.
\end{equation*}
\end{assumption}

Proposition~\ref{proposition_1} establishes $r_T=O_P(a_T)$, $\Delta_T=O_P(D_T)$, and $\gamma_T\le C\Gamma_T$. Assumption~\ref{assumption_G} ensures that these errors are negligible at the rates required for bootstrap validity.
The conditions $L_T^{3-\nu}=o(T^{\nu/3})$ and $\Gamma_T\to0$ ensure the validity of the
high-dimensional Gaussian approximation, following Theorem~\ref{theorem_1} of \cite{chang2024}.
The condition $D_T\ell_T^2\to0$ yields $\Delta_T\ell_T^2=o_P(1)$, which is sufficient for Gaussian comparison and uniform studentization.

The bandwidth restrictions jointly balance kernel bias and sampling
variation while allowing $k_T$ to grow. If $b_{-,T}\asymp b_{+,T}\asymp T^\rho$ for some $0<\rho<1/3$, they accommodate every fixed polynomial growth rate of $k_T$ and, for sufficiently small $c>0$ depending on $(\rho,\nu)$, also permit $\log k_T=o(T^c)$.

\paragraph*{Compatibility of the implemented bandwidth.}
The bandwidth interval in~\eqref{eq:implemented_bandwidth} satisfies
$b_{-,T}\asymp b_{+,T}\asymp T^{1/5}$ for all sufficiently large $T$.
Writing $L_T=\log(2k_TT)$ as in Assumption~\ref{assumption_G}, substitution into the covariance error bound gives
\[
 D_T\ell_T^2
 \lesssim
 T^{-2/5}\ell_T^2
 +T^{-1/5}\sqrt{L_T}\,\ell_T^2
 +T^{-3/5}L_T^{3+1/\nu}\ell_T^2\log(eT).
\]
Together with the Gaussian approximation conditions in Assumption~\ref{assumption_G}, the required rates hold whenever $k_T=O(T^c)$ for any fixed $c>0$. They also hold when $\log k_T=O(T^\kappa)$ with
\[
 0<\kappa<\min\left\{\frac{\nu}{3(3-\nu)},\frac{2}{25}\right\}.
\]
For a fixed instrument dictionary, the same interval satisfies $b_{-,T}\to\infty$ and $b_{+,T}^3/T\to0$, as required by Assumption~\ref{assumption_F}.

\subsection{Assumptions for a fixed instrument dictionary}\label{section_3.2}

When the instrument dictionary is fixed, the high-dimensional conditions above can be replaced by weaker, explicit moment and dependence conditions. The resulting branch allows polynomial temporal dependence and does not require stationarity.

{
\begin{assumption}\label{assumption_F}
Let $k_T=k<\infty$ be fixed and maintain~\eqref{model}.
Suppose that, for some fixed constants
$\eta>0$, $a>0$, $C<\infty$, and $c_\sigma>0$,
\begin{equation*}
\sup_{T\ge1}\max_{t\le T}
\mathbb E\|\boldsymbol\psi_t\|_2^{4+\eta}
\le C,
\qquad
\alpha_{\psi,T}(h)
\le C(1+h)^{-a},
\quad 1\le h<T,
\end{equation*}
where
$
a>\max\left\{
{(4+\eta)}/{\eta},\
{3(4+\eta)}/{(2+\eta)}
\right\},
\
\inf_{T\ge1}\min_{1\le j\le k}
\sigma_{j,T}^2\ge c_\sigma.
$

The population moments
defining $\mathbf Q_T$ and
$\{\mathbf a_{j,T}\}_{j=1}^k$ exist, and that
$
\lambda_{\min}(\mathbf Q_T)\ge c_Q>0
$
uniformly in $T$.
Define the collection of scalar processes
$
\mathcal H_T^F
:=
\bigl\{
\{w_{tr}w_{ts}\}_{t=1}^T:
1\le r,s\le g
\bigr\}
\cup
\bigl\{
\{w_{tr}\varepsilon_t\}_{t=1}^T:
1\le r\le g
\bigr\}
\cup
\bigl\{
\{w_{tr}v_{tj}\}_{t=1}^T:
1\le r\le g,\ 1\le j\le k
\bigr\}.
$
For each
$\{H_t\}_{t=1}^T\in\mathcal H_T^F$,
let $\alpha_{H,T}(h)$ denote its
$\alpha$-mixing coefficient.
For some fixed $q>2$ and $C_H>0$,
\begin{equation*}
\sup_{T\ge1}
\max_{\{H_t\}\in\mathcal H_T^F}
\max_{t\le T}
\|H_t\|_{L^q}
\le C_H,
\end{equation*}
and
\begin{equation*}
\sup_{T\ge1}
\max_{\{H_t\}\in\mathcal H_T^F}
\sum_{h=1}^{T-1}
\alpha_{H,T}(h)^{1-2/q}
\le C_H.
\end{equation*}

Finally, the admissible bandwidth interval
$\mathcal B_T=[b_{-,T},b_{+,T}]$
satisfies, for all sufficiently large $T$,
\begin{equation*}
1\le b_{-,T}\le b_{+,T}\le T/2,
\qquad
b_{-,T}\to\infty,
\qquad
\frac{b_{+,T}^3}{T}\to0.
\end{equation*}
\end{assumption}

}

Assumption~\ref{assumption_F} provides a separate and weaker set of conditions for a fixed instrument dictionary. With $k$ fixed, the high-dimensional tail, concentration, and dimension-growth conditions in Assumptions~\ref{assumption_S}--\ref{assumption_G} can be replaced by finite-moment and polynomial-mixing conditions. Neither stationarity nor convergence of the score covariance matrix to a fixed limit is required.

{The score conditions require uniformly bounded $(4+\eta)$th moments and polynomially decaying $\alpha$-mixing coefficients. Related moment and dependence conditions arise in identification-robust inference \citep{andrews2019identification} and classical HAC covariance estimation \citep{andrews1991}.
These conditions are sufficient both for the finite-dimensional Gaussian approximation and for uniform kernel covariance estimation.
The two lower bounds on the mixing exponent $a$ serve different purposes. The condition $a\eta/(4+\eta)>1$ ensures sufficiently weak dependence among lagged score products to control the stochastic error of the kernel covariance estimator, whereas $a(2+\eta)/(4+\eta)>3$ ensures sufficiently fast decay of the score autocovariances to control the smoothing bias of the quadratic-spectral kernel. For example, when $\eta=1$, these conditions require uniformly bounded fifth moments of the scores and $a>5$.
}

With fixed \(k\) and \(g\), only finitely many nuisance projections must be estimated. Uniformly bounded $q$th moments for some $q>2$, together with summable scalar mixing coefficients, yield root-$T$ nuisance estimation rates. Unlike part~(iii) of Assumption~\ref{assumption_N}, these conditions also permit sufficiently fast polynomial decay.
Finally, the bandwidth conditions ensure that the kernel bias and stochastic covariance estimation error vanish uniformly over $\mathcal B_T$.

\section{Approximation and size}\label{section_4}

Let
$
\bar{\bm \psi}_T
=
T^{-1}\sum_{t=1}^T {\bm \psi}_t,
$
and let $\mathbf \Psi_c$ be the $T\times k_T$ matrix whose $t$th row is
$(\bm \psi_t-\bar {\bm \psi}_T)^\top$. Define the oracle covariance estimator by
$
\widehat {\mathbf \Omega}_T^{\,o}(b)
=
T^{-1} {\mathbf \Psi}_c^\top {\mathbf \Theta}(b) {\mathbf \Psi}_c.
$
Equivalently, for $0\le h<T$, define
$
\widehat {\mathbf H}_h^{\,o}
=
\frac1T\sum_{t=h+1}^T
({\bm \psi}_t-\bar{\bm \psi}_T)
({\bm \psi}_{t-h}-\bar{\bm \psi}_T)^\top,
$
and set
$
\widehat {\mathbf H}_{-h}^{\,o}
=
(\widehat {\mathbf H}_h^{\,o})^\top,
\ 1\le h<T.
$
Since the QS kernel is even,
\[
\widehat {\mathbf \Omega}_T^{\,o}(b)
=
\sum_{h=-T+1}^{T-1}
K(h/b)\widehat {\mathbf H}_h^{\,o}
=
\widehat {\mathbf H}_0^{\,o}
+
\sum_{h=1}^{T-1}
K(h/b)
\left\{
\widehat {\mathbf H}_h^{\,o}
+
(\widehat {\mathbf H}_h^{\,o})^\top
\right\}.
\]
All suprema over $b$ below are over the deterministic interval $\mathcal B_T$.

\begin{proposition}\label{proposition_1}
Suppose that $H_0$ holds. Let
$
\mathcal B_T=[b_{-,T},b_{+,T}],
\
1\le b_{-,T}\le b_{+,T}\le T/2,
$
and define
$
r_T
:=
\max_{1\le j\le k_T}
|U_{j,T}-S_{T,j}|,
$
$
\Delta_T
:=
\sup_{b\in\mathcal B_T}
\left\|
\widehat{\boldsymbol\Omega}_T(b)
-
\boldsymbol\Omega_T
\right\|_{\max}.
$
For
$\mathbf G_T\sim N(\mathbf0,\boldsymbol\Omega_T)$, let
$
\gamma_T
:=
\sup_{A\in\mathcal R^{k_T}}
\left|
\Pr(\mathbf S_T\in A)
-
\Pr(\mathbf G_T\in A)
\right|.
$
\begin{enumerate}
\item[(a)] \textbf{Growing-dimensional branch.}

\begin{enumerate}
\item[(i)] \textit{Oracle score variances.}
Under Assumption~\ref{assumption_S},
$
\sup_T
\max_{1\le j\le k_T}
\sigma_{j,T}^2
\le C.
$

\item[(ii)] \textit{Numerator approximation.}
Under parts (i)--(ii) of
Assumption~\ref{assumption_N},
$
\Pr\{
\lambda_{\min}(\widehat{\mathbf Q}_T)$ $
\ge c_Q/2
\}
\to 1.
$
If, in addition, part (iii) of
Assumption~\ref{assumption_N} holds, then
$
r_T=O_P(a_T).
$

\item[(iii)] \textit{Covariance approximation.}
Under Assumption~\ref{assumption_S} and~\ref{assumption_N}, if $D_T=o(1)$, then
$
\Delta_T
=
O_P(D_T).
$

\item[(iv)] \textit{Gaussian approximation.}
Under Assumption~\ref{assumption_S}, if
$
L_T^{3-\nu}
=
o(T^{\nu/3}),
$
then
$
\gamma_T
\le
C\Gamma_T.
$
In particular, if also $\Gamma_T\to0$, as required in
Assumption~\ref{assumption_G}, then
$
\gamma_T=o(1).
$
\end{enumerate}

Under the full conditions of
Assumptions~\ref{assumption_S},
\ref{assumption_N}, and
\ref{assumption_G}, the preceding bounds imply
\[
\Delta_T\ell_T^2=o_P(1),
\quad
r_T\sqrt{L_T}=o_P(1),
\quad
\gamma_T=o(1).
\]

\item[(b)] \textbf{Fixed-dimensional branch.}
Suppose that $k_T=k<\infty$.

\begin{enumerate}
\item[(i)] \textit{Oracle score variances.}
Under the score moment and mixing conditions in
Assumption~\ref{assumption_F},
$
\sup_T
\max_{1\le j\le k}
\sigma_{j,T}^2
\le C.
$

\item[(ii)] \textit{Numerator approximation.}
Under the nuisance-moment, dependence, and nonsingularity
conditions in Assumption~\ref{assumption_F},
\[
\Pr\left\{
\lambda_{\min}(\widehat{\mathbf Q}_T)
\ge c_Q/2
\right\}
\to 1,
\quad
r_T=O_P(T^{-1/2}).
\]

\item[(iii)] \textit{Covariance approximation.}
Under the score, nuisance, and bandwidth conditions
in Assumption~\ref{assumption_F},
$
\Delta_T
=
O_P(D_T^F)
=
o_P(1),
$
where
$
D_T^F
:=
b_{-,T}^{-2}
+
\frac{b_{+,T}^{3/2}}{\sqrt T}.
$

\item[(iv)] \textit{Gaussian approximation.}
Under the score moment, mixing, and marginal-variance conditions
in Assumption~\ref{assumption_F},
$
\gamma_T=o(1).
$
\end{enumerate}
\end{enumerate}
\end{proposition}

\setcounter{theorem}{0}
\begin{theorem}\label{theorem_1}
Suppose that $H_0$ holds. Assume either Assumptions~\ref{assumption_S}--\ref{assumption_G} for the growing-dimensional branch, or Assumption~\ref{assumption_F} for the fixed-dimensional branch.
Then, for every fixed $\alpha\in(0,1)$,
\[
\sup_{\widehat b_T\in\mathfrak B_T}
\left|
\Pr_{H_0}
\left\{
\widehat Q_T(\widehat b_T)
>
\widehat q_{1-\alpha}(\widehat b_T)
\right\}
-\alpha
\right|
\to0.
\]
The conclusion remains valid if the exact conditional quantile is replaced by its empirical counterpart computed from $B_T\to\infty$ fresh, conditionally independent bootstrap draws generated after $\widehat b_T$ is selected.
\end{theorem}

\section{Power}\label{section_5}

To study the power of the KMSS test, consider a sequence of alternatives under which the true structural coefficient is
$\boldsymbol{\beta}=\boldsymbol{\beta}_0+\mathbf h_T$,
where $\mathbf h_T\in\mathbb R^p$ is deterministic and may depend on $T$.
We maintain the structural model and the identifying moment restrictions
$\E(z_{tj}\varepsilon_t)=0$ for all $j\leq k_T$ and $t\leq T$, and
$\E(\mathbf w_t\varepsilon_t)=\mathbf 0$.
All expectations appearing below are assumed to be finite.

Under alternatives, the null-imposed outcome contains an additional component $\mathbf x_t^\top\mathbf h_T$. To characterize the identifying information that remains after adjusting for exogenous controls, we first project this component onto the controls. Define
$
\mathbf A_T
=
\mathbf Q_T^{-1}T^{-1}
\sum_{t=1}^T
\E(\mathbf w_t\mathbf x_t^\top),\allowbreak\
\boldsymbol{\delta}_T^A
=
\boldsymbol{\delta}+\mathbf A_T\mathbf h_T,\allowbreak\
\nu_t^A
=
\varepsilon_t+
(\mathbf x_t-\mathbf A_T^\top\mathbf w_t)^\top\mathbf h_T.
$
Here, $\mathbf A_T$ is the coefficient matrix of the time-averaged population linear projection of $\mathbf x_t$ onto $\mathbf w_t$. The null-imposed outcome can then be expressed as
\[
y_t-\mathbf x_t^\top\boldsymbol{\beta}_0
=
\mathbf w_t^\top\boldsymbol{\delta}_T^A+\nu_t^A,
\qquad
T^{-1}\sum_{t=1}^T
\E(\mathbf w_t\nu_t^A)=\mathbf 0.
\]
Thus, $\boldsymbol{\delta}_T^A$ absorbs the component of the alternative explained by the controls, while $\nu_t^A$ retains the remaining variation.

We next characterize how this remaining variation enters the instrument-specific moments. Let
$\chi_{tj}=v_{tj}\nu_t^A$ denote the population residualized score under $H_1$, and write
$\boldsymbol{\chi}_t
=(\chi_{t1},\ldots,\chi_{t k_T})^\top$.
The time-averaged population signal is defined as
\begin{equation*}
\boldsymbol{\mu}_T
=
T^{-1}\sum_{t=1}^T\E(\boldsymbol{\chi}_t),
\quad
\mu_{j,T}
=
T^{-1}\sum_{t=1}^T\E(\chi_{tj})
=
\left\{
T^{-1}\sum_{t=1}^T
\E(v_{tj}\mathbf x_t^\top)
\right\}\mathbf h_T.
\end{equation*}
The second equality follows from the structural moment restrictions and the time-averaged orthogonality condition
$T^{-1}\sum_{t=1}^T\E(\mathbf w_tv_{tj})=\mathbf 0$.
Hence, $\mu_{j,T}$ measures the signal associated with the $j$th instrument after accounting for the controls.

To relate this population signal to the statistic, suppose that the sample control Gram matrix is invertible when $g>0$. The sample projection normal equations yield the exact decomposition
\begin{equation}\label{eq:alt_power_decomposition}
U_{j,T}
=
\sqrt T\,\mu_{j,T}
+
Z_{j,T}^A-R_{j,T}^A,
\end{equation}
where
$
Z_{j,T}^A
=
T^{-1/2}\sum_{t=1}^T
\{\chi_{tj}-\E(\chi_{tj})\},
\
R_{j,T}^A
=
(\widehat{\mathbf a}_j-\mathbf a_{j,T})^\top
T^{-1/2}\sum_{t=1}^T
\mathbf w_t\nu_t^A.
$

This decomposition separates the observed moment sum into three components: the population signal $\sqrt T\,\mu_{j,T}$, the centered stochastic fluctuation $Z_{j,T}^A$, and the remainder $R_{j,T}^A$ arising from estimation of the instrument projection. It provides the basis for establishing power consistency when the signal in at least one instrument coordinate is sufficiently large relative to the stochastic fluctuation and estimation error. The following result formalizes this argument under moment and dependence conditions on a deterministic instrument coordinate and the associated nuisance projection processes.

\begin{assumption}\label{assumption_R}
The number of instruments $k_T$ may be fixed or diverge with $T$. There exists a deterministic
sequence of indices $\{j_T\}_{T\ge1}$, with $j_T\in\{1,\ldots,k_T\}$, such that the following
conditions hold uniformly in $T$.

\begin{enumerate}
\item[(i)] \textit{Score moments and dependence.}
There exist fixed constants $\eta_R>0$, $C_R<\infty$, and $c_R>0$ such that
\begin{equation*}\label{eq:assumption_R_score}
\begin{aligned}
&\sup_{T\ge1}\max_{1\le t\le T}
\E|\chi_{t j_T}|^{4+\eta_R}\le C_R,
\quad
\sup_{T\ge1}
\sum_{h=1}^{T-1}
\alpha_{\chi_{j_T},T}(h)^{
  \eta_R/(4+\eta_R)}
\le C_R,
\end{aligned}
\end{equation*}
and
\[
\inf_{T\ge1}
\frac1T\sum_{t=1}^T
\E\left[
(\chi_{t j_T}-\mu_{j_T,T})^2
\right]
\ge c_R.
\]
Here $\alpha_{\chi_{j_T},T}(h)$ denotes
the $\alpha$-mixing coefficient of the scalar
process $\{\chi_{t j_T}\}_{t=1}^T$.

\item[(ii)] \textit{Nuisance projection conditions.}
The population moments defining
$\mathbf Q_T$, $\mathbf a_{j_T,T}$, and
$\mathbf A_T$ exist, and
$
\inf_{T\ge1}
\lambda_{\min}(\mathbf Q_T)\ge c_Q>0.
$
Define the collection of scalar processes
$
\mathcal H_T^A
:=
\bigl\{
\{w_{tr}w_{ts}\}_{t=1}^T:
1\le r,s\le g
\bigr\}
\cup
\bigl\{
\{w_{tr}\nu_t^A\}_{t=1}^T:
1\le r\le g
\bigr\}
\cup
\bigl\{
\{w_{tr}v_{t j_T}\}_{t=1}^T:
1\le r\le g
\bigr\}.
$
For each
$\{H_t\}_{t=1}^T\in\mathcal H_T^A$,
let $\alpha_{H,T}(h)$ denote its
$\alpha$-mixing coefficient.
Suppose there exist a fixed $q_R>2$ and
$C_R'<\infty$ such that
\begin{equation*}\label{eq:assumption_R_nuisance}
\begin{aligned}
&\sup_{T\ge1}
\max_{\{H_t\}\in\mathcal H_T^A}
\max_{1\le t\le T}
\|H_t\|_{L^{q_R}}
\le C_R',
\quad
\sup_{T\ge1}
\max_{\{H_t\}\in\mathcal H_T^A}
\sum_{h=1}^{T-1}
\alpha_{H,T}(h)^{1-2/q_R}
\le C_R'.
\end{aligned}
\end{equation*}

\item[(iii)] \textit{Bandwidth restriction.}
The deterministic bandwidth interval
$\mathcal B_T=[b_{-,T},b_{+,T}]$ satisfies
\[
1\le b_{-,T}\le b_{+,T}\le T/2
\]
for all sufficiently large $T$.
\end{enumerate}
\end{assumption}

Assumption~\ref{assumption_R} provides sufficient conditions for power consistency
under a sequence of alternatives. Unlike the null approximation conditions, these restrictions concern only one deterministic score coordinate $j_T$ and its associated nuisance processes.
Part~(i) imposes finite $(4+\eta_R)$th moments and summable temporal dependence
on the selected score process. These conditions control the fluctuations of the score sum and its empirical second moment. The nondegeneracy condition ensures that the sample-centered score variance remains bounded away from zero with probability approaching one, while allowing time-varying score means.
Part~(ii) imposes moment and dependence conditions on the finitely many products entering nuisance estimation. They yield root-$T$ convergence of the control coefficient estimator toward its alternative-specific population projection $\boldsymbol\delta_T^A$, and of the selected
instrument projection estimator toward $\mathbf a_{j_T,T}$. These rates also control the fitted-score approximation error.
Part~(iii) restricts the admissible bandwidth interval.
Unlike size validity, power consistency only requires control of the selected score coordinate, rather than uniform consistency of the full score covariance estimator under the alternative.

\begin{theorem}\label{theorem_2}
Consider the alternative sequence described
above and fix $\alpha\in(0,1)$.
Suppose that Assumption~\ref{assumption_R} holds, and let $j_T$ be the deterministic
instrument index specified there.
If
\begin{equation}
 \frac{\sqrt T\,|\mu_{j_T,T}|}
      {\sqrt{b_{+,T}}\,c_{T,\alpha}^{\mathrm{Bon}}}
 \to\infty,
 \label{eq:power-signal}
\end{equation}
then
\begin{equation*}
 \inf_{\widehat b_T\in\mathfrak B_T}
 \Pr_A\!\left\{
   \widehat Q_T(\widehat b_T)>
   \widehat q_{1-\alpha}(\widehat b_T)
 \right\}\to1.
 \label{eq:power-consistency}
\end{equation*}
The same conclusion holds when
$\widehat q_{1-\alpha}(\widehat b_T)$ is replaced by
$\widehat q_{1-\alpha}^{(B_T)}(\widehat b_T)$,
the empirical conditional quantile computed from $B_T\to\infty$
fresh, conditionally independent bootstrap draws generated after
$\widehat b_T$ is selected.
\end{theorem}

\begin{remark}\label{remark:power_signal}
The signal condition in~\eqref{eq:power-signal} requires the effective population moment of at least one instrument to dominate the detection scale \(\sqrt{b_{+,T}/T},c_{T,\alpha}^{\mathrm{Bon}}\). This scale follows from the uniform bound \(\sup_{b\in\mathcal B_T}\widehat{\sigma}_{j_T}(b)=O_P(\sqrt{b{+,T}})\) on the estimated score standard deviation and the upper bound \(c_{T,\alpha}^{\mathrm{Bon}}\) on the conditional bootstrap critical value.

For example, consider a fixed alternative under which $|\mu_{j_T,T}|\geq c_\mu>0$ for all sufficiently large $T$. The signal condition is then satisfied whenever
$
{b_{+,T}(c^{\mathrm{Bon}}_{T,\alpha})^2}/{T}
\to 0.
$
For fixed $k_T$, this reduces to $b_{+,T}=o(T)$, whereas for diverging $k_T$, it reduces to $b_{+,T}\log k_T=o(T)$.
To illustrate, let $b_{+,T}\asymp T^{1/5}$. The signal ratio diverges at least at rate $T^{2/5}$ when $k_T$ is fixed, $T^{2/5}/\sqrt{\log T}$ when $k_T=T^2$, and $T^{3/8}$ when
$k_T=\lceil\exp(T^{1/20})\rceil$.
Thus, the signal requirement accommodates fixed, polynomially growing, and exponentially growing instrument dimensions under nonvanishing effective signals.
\end{remark}

\section{Simulation studies}\label{section_6}
We evaluate the finite-sample size and power of the proposed KMSS test through two simulation studies. Study 1 adopts an NKPC design with sparse and factor-driven identification, while Study 2 considers high-dimensional instruments with a nonfactor structure under serial dependence and cross-sectional correlation. Both studies include specifications with and without unknown nuisance coefficients to assess the effect of control estimation on finite-sample performance. We compare KMSS with the Sup Score test of \citet{Dovi2025} and the factor-based Anderson--Rubin (AR) test of \citet{kapetanios2016factor}, hereafter referred to as Sup Score and Factor AR, respectively.

\subsection{Study 1: NKPC design based on \texorpdfstring{\citet{Dovi2025}}{Dov\`i (2025)}}
\label{section_6.1}

Our first experiment examines the proposed KMSS test in
an NKPC design with many potentially weak instruments. The experiment adapts
\citet{Dovi2025}, building on the NKPC simulations of
\citet{mavroeidis2014empirical}. The underlying rational-expectations NKPC is
\[
  (1-\gamma)\Delta\pi_t
  =\lambda s_t+\gamma\mathbb E_t(\Delta\pi_{t+1})+u_t,
\]
where $\Delta\pi_t=\pi_t-\pi_{t-1}$, $\pi_t$ is the inflation rate,
$s_t$ is the forcing variable, and $\mathbb E_t(\cdot)$ denotes conditional
expectation given information available at time $t$. The parameters $\gamma$
and $\lambda$ govern the forward-looking inflation term and the forcing
variable, respectively, while $u_t$ is an unobserved disturbance.

Replacing expected future inflation changes by their realizations gives
\[
\begin{aligned}
  (1-\gamma)\Delta\pi_t
    =\lambda s_t+\gamma\Delta\pi_{t+1}+\varepsilon_t,\quad
  \varepsilon_t
    :=u_t-\gamma\{\pi_{t+1}-\mathbb E_t(\pi_{t+1})\}.
\end{aligned}
\]
Using $\Delta\pi_{t+1}=\pi_{t+1}-\pi_t$ and
$\Delta\pi_t=\pi_t-\pi_{t-1}$, we obtain
\[
\begin{aligned}
  (1-\gamma)(\pi_t-\pi_{t-1})
    &=\lambda s_t+\gamma(\pi_{t+1}-\pi_t)+\varepsilon_t,\\
  \pi_t
    &=\gamma\pi_{t+1}+(1-\gamma)\pi_{t-1}
      +\lambda s_t+\varepsilon_t.
\end{aligned}
\]
The simulation sets the true intercept to zero. Allowing this intercept
to be treated as either known or unknown, the equation used for inference is
\begin{equation}
  \Delta\pi_t
    =C+\gamma(\pi_{t+1}-\pi_{t-1})+\lambda s_t+\varepsilon_t,
  \label{eq:study1-nkpc}
\end{equation}
where $C=0$ in the data-generating process. Under rational expectations and
$\mathbb E_{t-1}(u_t)=0$, the composite disturbance satisfies
$\mathbb E_{t-1}(\varepsilon_t)=0$, yielding
$\mathbb E(\mathbf{z}_t\varepsilon_t)=\mathbf{0}$ for instruments $\mathbf{z}_t$ predetermined at time
$t-1$. In the notation of Section~\ref{section_2},
$y_t=\Delta\pi_t$, $\mathbf{x}_t=(\pi_{t+1}-\pi_{t-1},s_t)^\top$, and
$\boldsymbol{\beta}=(\gamma,\lambda)^\top$. Both components of $\mathbf{x}_t$ are treated as
potentially endogenous. When $C$ is unknown, the only control is $w_t=1$
with nuisance coefficient $\delta=C$; when $C=0$ is known, the control
term is omitted.

To generate the endogenous variables and their lagged instruments, define the
three-dimensional state $\mathbf{a}_t=(\pi_t,s_t,f_t)^\top$, where $f_t$ is a scalar
factor unobserved by the econometrician. We generate a stable VAR(1),
\begin{equation*}
  \mathbf{a}_t=\mathbf{A}(\lambda)\mathbf{a}_{t-1}+\boldsymbol{\eta}_t,\qquad
  \boldsymbol{\eta}_t\overset{\mathrm{i.i.d.}}{\sim}N(\mathbf{0},\boldsymbol{\Sigma}_\eta),\qquad
  \boldsymbol{\Sigma}_\eta=\begin{pmatrix}
    0.07&0.03&0\\
    0.03&0.70&0\\
    0&0&0.10
  \end{pmatrix}.
  \label{eq:study1-var}
\end{equation*}
Here $\boldsymbol{\eta}_t$ is the vector of reduced-form innovations and $\mathbf{A}(\lambda)$
is the transition matrix. The benchmark values $\gamma=0.70$ and
$\lambda_0=0.03$, together with the upper-left $2\times2$ innovation
covariance block, are motivated by the quarterly U.S. calibration of
\citet{mavroeidis2014empirical}. The factor innovation variance $0.10$ and the
persistence coefficient $0.75$ follow the high-dimensional extension in
\citet{Dovi2025}.
We consider two transition matrices:
\begin{equation*}
  \begin{aligned}
    \mathbf{A}_{\mathrm{sparse}}(\lambda)
    &=\begin{pmatrix}
       3/7 & 30\lambda/7 & 0\\
       0   & 0.75 & 0\\
       0   & 0 & 0.75
      \end{pmatrix},
    &\qquad
    \mathbf{A}_{\mathrm{factor}}(\lambda)
    &=\begin{pmatrix}
       3/7 & 0 & 30\lambda/7\\
       0   & 0 & 0.75\\
       0   & 0 & 0.75
      \end{pmatrix}.
  \end{aligned}
  \label{eq:study1-transition}
\end{equation*}
The inflation equations in these matrices satisfy the cross-equation
restrictions implied by \eqref{eq:study1-nkpc} under rational expectations.
For the stable solution with $\gamma=0.70$, the autoregressive coefficient in the reduced-form inflation equation is
$(1-\gamma)/\gamma=3/7$; the nonzero off-diagonal coefficient in that
equation is $30\lambda/7$, linking inflation to lagged $s_t$ or $f_t$,
respectively. The composite disturbance $\varepsilon_t$ is obtained by
substituting the simulated vector autoregression (VAR) path into \eqref{eq:study1-nkpc}; the
resulting error is orthogonal to information available at $t-1$.
In the sparse design, $f_t$ is independent of $(\pi_t,s_t)$, so the informative
instruments are the observed macroeconomic lags. In the factor design,
$f_{t-1}$ enters the dynamics of both $s_t$ and $\pi_t$, making lagged
measurements of the factor informative for the NKPC parameters.

The econometrician observes $q$ noisy measurements of the factor rather than
$f_t$ itself. Let $\mathbf{q}_t\in\mathbb R^q$ denote these measurements and
$\boldsymbol{\xi}_Q=(\xi_{Q,1},\ldots,\xi_{Q,q})^\top$ their loadings. We specify
\begin{equation*}
  \mathbf{q}_t=\boldsymbol{\xi}_Q f_t+\mathbf{u}_t^Q,\qquad
  \mathbf{u}_t^Q\overset{\mathrm{i.i.d.}}{\sim}
  N\!\left(\mathbf{0},\operatorname{diag}\{\sigma_{Q,1}^2,\ldots,\sigma_{Q,q}^2\}\right),
  \qquad
  \mathbf{z}_t=(\pi_{t-1},s_{t-1},\mathbf{q}_{t-1}^\top)^\top,
  \label{eq:study1-proxies}
\end{equation*}
where $\mathbf{u}_t^Q$ is independent of the VAR innovations at all dates. Thus
$\mathbf{z}_t$ is the $(q+2)$-dimensional instrument vector used by the tests.

We calibrate the proxy loadings and noise variances from the February 2025
vintage of FRED-QD \citep{McCrackenNg2021}. We apply the series-specific
transformations, flag observations farther than ten interquartile ranges from
the transformed-series median, and retain series that are complete and
nonconstant over 1990Q1--2019Q4. The resulting panel comprises $H=120$
quarters and $q=229$ series. Let $L_{hj}$ denote series $j$ after centering
and scaling to unit sample variance, and let $\widehat f_h$ be the similarly
standardized first principal component, $h=1,\ldots,H$. For each
$j=1,\ldots,q$, we set
\begin{equation*}
  \xi_{Q,j}
    =\frac{\sum_{h=1}^{H}L_{hj}\widehat f_h}
            {\sum_{h=1}^{H}\widehat f_h^2},\qquad
  \sigma_{Q,j}^2
    =\frac{1}{H}\sum_{h=1}^{H}
       (L_{hj}-\xi_{Q,j}\widehat f_h)^2.
  \label{eq:study1-pca-calibration}
\end{equation*}
The simulated instrument dictionary therefore contains $k=q+2=231$
coordinates.
Each Monte Carlo replication generates 300 observations after a burn-in of
100 periods. The lead and lag in \eqref{eq:study1-nkpc} leave $T=298$
observations for testing. We test
$H_0:\boldsymbol{\beta}=\boldsymbol{\beta}_0=(0.70,0.03)^\top$ at nominal level $\alpha=0.10$,
fixing the true $\gamma=0.70$ and varying the true $\lambda$ from $-0.09$
to $0.15$ in increments of $0.01$. The transition matrix is recalculated
at each value of $\lambda$. We use 1000 replications and common innovation
draws across parameter values and designs.

We compare the KMSS test with the Sup Score procedure of
\citet{Dovi2025} and the factor-based Anderson--Rubin test (Factor AR) of
\citet{kapetanios2016factor}. The proposed test uses the QS kernel,
the standardized-score AR(1) plug-in bandwidth projected onto
$
  [\max\{1,T^{1/5}/2\},\min\{T/2,2T^{1/5}\}],
$
and 1000 Gaussian multiplier draws. Sup Score uses 42 nonoverlapping blocks of length seven
(the final four observations are omitted) and the analytical critical value
$1.1\Phi^{-1}\{1-\alpha/(2k)\}$. Factor AR extracts principal components
from the column-centered, unscaled instrument matrix, chooses the number
$\widehat r\in\{1,\ldots,10\}$ by the $IC_{p1}$ information criterion of
\citet{BaiNg2002}, and uses a four-lag Bartlett heteroskedasticity- and
autocorrelation-consistent (HAC) covariance estimator based on auxiliary-regression
residuals.
With an unknown intercept, KMSS residualizes
both the instruments and the null-imposed outcome on the constant, whereas
Sup Score concentrates out the intercept from the null residual. Factor AR
adds a constant to the factor instruments and takes the largest joint-test
$p$-value over $C\in\{-0.5,-0.4,\ldots,0.5\}$, using a
$\chi^2_{\widehat r+1}$ reference distribution.

Table~\ref{tab:study1-size} reports empirical null rejection frequencies.
KMSS rejects in $0.102$--$0.106$ of replications
across the four configurations, close to the nominal level. Sup Score
rejects in $0.003$ of replications in each configuration. Factor AR has
null rejection frequencies of $0.085$ and $0.068$ with a known intercept,
falling to $0.040$ and $0.013$ after projection over the unknown intercept.

\begin{table}[!t]
 \centering
 \caption{Null rejection frequencies in the NKPC design. The null is
 $H_0:(\gamma,\lambda)=(0.70,0.03)$; the nominal level is $0.10$.
 Each entry is based on 1000 Monte Carlo replications.}
 \label{tab:study1-size}
 \begin{tabular}{lcccc}
  \toprule
  &\multicolumn{2}{c}{$C=0$ known}&\multicolumn{2}{c}{$C$ unknown}\\
  \cmidrule(lr){2-3}\cmidrule(lr){4-5}
  Method & Sparse & Factor & Sparse & Factor\\
  \midrule
  KMSS & 0.102 & 0.105 & 0.106 & 0.104\\
  Sup Score                    & 0.003 & 0.003 & 0.003 & 0.003\\
  Factor AR                    & 0.085 & 0.068 & 0.040 & 0.013\\
  \bottomrule
 \end{tabular}
\end{table}

\begin{figure}[!t]
 \centering
 \includegraphics[width=1\linewidth]{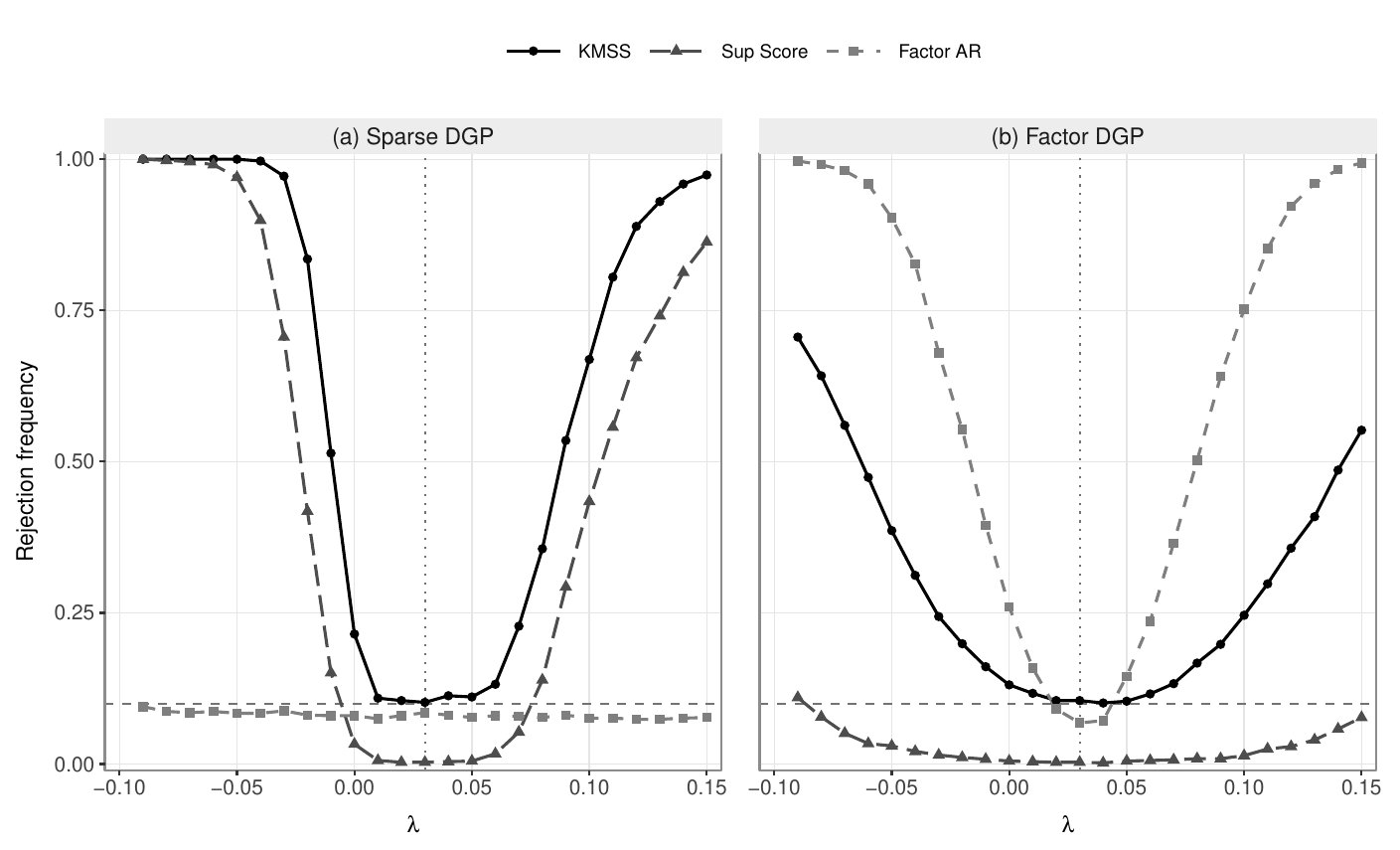}
 \caption{Rejection frequencies with a known zero intercept.
 The horizontal and vertical reference lines indicate the nominal
 level and the null value of $\lambda$, respectively.}
 \label{fig:study1-known}
\end{figure}

\begin{figure}[!t]
 \centering
 \includegraphics[width=1\linewidth]{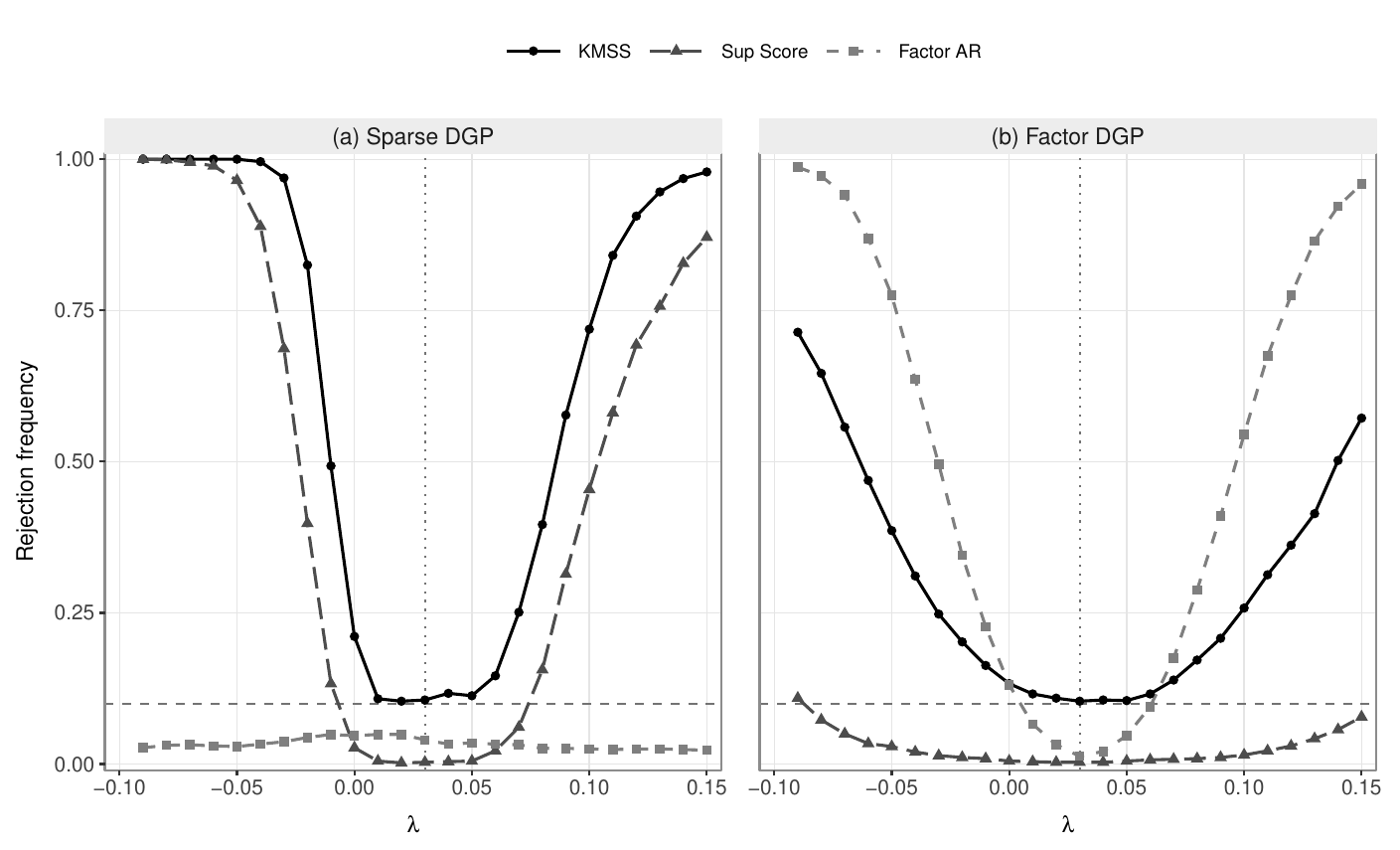}
 \caption{Rejection frequencies with an unknown intercept. The horizontal and vertical reference lines indicate the nominal
 level and the null value of $\lambda$, respectively.}
 \label{fig:study1-unknown}
\end{figure}

Figure~\ref{fig:study1-known} presents rejection frequencies when the
intercept is known. In the sparse design, KMSS exhibits substantially
higher rejection frequencies than Sup Score across most alternatives,
whereas Factor AR has little power because the proxy panel carries
no identifying information. In the factor design, Factor AR is the
most powerful against alternatives farther from the null, while KMSS
continues to outperform Sup Score.
{The power advantage of KMSS over Sup Score can be partly attributed to its joint bootstrap calibration, which accounts for dependence among instrument-specific scores induced by the common factor and thus reduces the conservatism associated with the inflated Bonferroni critical value. Differences in studentization, with KMSS employing centered kernel-based covariance estimation rather than uncentered block self-normalization, may also contribute to the observed power gap.}
Figure~\ref{fig:study1-unknown} presents the results with an unknown
intercept. The rejection frequencies of KMSS and Sup Score remain
largely unchanged in both designs. In contrast, projecting out the intercept reduces the power of Factor AR, although it remains the most powerful against distant alternatives in the factor design.

\FloatBarrier

\subsection{Study 2: High-dimensional IV design under temporal dependence}
\label{section_6.2}

Our second experiment examines high-dimensional IV inference with a nonfactor
instrument panel under serial dependence. We consider
\begin{equation*}
  y_t=\beta x_t+\mathbf{w}_t^\top\boldsymbol{\delta}+\varepsilon_t,
  \label{eq:study2_model}
\end{equation*}
where $x_t$ is a scalar endogenous regressor, $\mathbf{w}_t$ contains exogenous
controls, and $\varepsilon_t$ is the structural disturbance. The control
term is omitted in the specification without controls. We test
$H_0:\beta=\beta_0=1$.

We construct a $k$-dimensional instrument process with cross-sectional
correlation and first-order moving-average (MA(1)) dependence. Following the Gaussian Toeplitz design of
\citet{Belloni2012}, let
$\boldsymbol{\eta}_t\overset{\mathrm{i.i.d.}}{\sim}N(\mathbf{0},\mathbf{R}_k)$, where
$(\mathbf{R}_k)_{ij}=0.5^{|i-j|}$ for $1\leq i,j\leq k$, and define
\begin{equation}
  \mathbf{d}_t=\frac{\boldsymbol{\eta}_t-0.1\boldsymbol{\eta}_{t-1}}{\sqrt{1+0.1^2}},
  \qquad
  q_t=\frac{\sum_{j=1}^{5}d_{tj}}
  {(\mathbf{1}_5^\top\mathbf{R}_5\mathbf{1}_5)^{1/2}},
  \label{eq:study2_instruments}
\end{equation}
where $d_{tj}$ is the $j$th coordinate of $\mathbf{d}_t$, $\mathbf{R}_5$ is the leading
$5\times5$ submatrix of $\mathbf{R}_k$, and $\mathbf{1}_5$ is the five-dimensional
vector of ones. The normalization gives $\operatorname{Var}(\mathbf{d}_t)=\mathbf{R}_k$,
whose eigenvalues remain bounded as $k$ increases. The standardized index
$q_t$, with $\operatorname{Var}(q_t)=1$, combines the first five instrument
coordinates to generate a sparse first-stage signal:
\begin{equation*}
\begin{aligned}
  x_t^\circ
    &=h_Tq_t+\sqrt{1-h_T^2}\,v_t
      =\mathbf{d}_t^\top\boldsymbol{\vartheta}_T+\sqrt{1-h_T^2}\,v_t,\\
  \vartheta_{j,T}
    &=\frac{h_T}{(\mathbf{1}_5^\top\mathbf{R}_5\mathbf{1}_5)^{1/2}}
      \mathbb{I}\{j\leq5\},\qquad
  h_T^2=\frac{\mu_{\mathrm{FS}}^2}{T+\mu_{\mathrm{FS}}^2},
\end{aligned}
\label{eq:study2_first_stage}
\end{equation*}
where $\boldsymbol{\vartheta}_T=(\vartheta_{1,T},\ldots,\vartheta_{k,T})^\top$ is the
first-stage coefficient vector and $v_t$ is the first-stage disturbance,
defined below. The first five coefficients are nonzero, and $h_T^2$ is the
population first-stage $R^2$. We set
$\mu_{\mathrm{FS}}^2\in\{30,180\}$ to vary instrument strength, where
$\mu_{\mathrm{FS}}^2=Th_T^2/(1-h_T^2)$.

To introduce endogeneity and serial dependence, let
$(\zeta_t,\nu_t)^\top\overset{\mathrm{i.i.d.}}{\sim}N(\mathbf{0},\mathbf{I}_2)$ be
independent of $\{\boldsymbol{\eta}_t\}$, and set $r_t=0.6\zeta_t+0.8\nu_t$. The
structural and first-stage disturbances follow
\begin{equation*}
  \varepsilon_t=\frac{\zeta_t+0.5\zeta_{t-1}}{\sqrt{1+0.5^2}},
  \qquad
  v_t=\frac{r_t+0.5r_{t-1}}{\sqrt{1+0.5^2}}.
  \label{eq:study2_negative_ma}
\end{equation*}
Both disturbances have unit variance and contemporaneous correlation
$0.6$.
Additional simulations under conditional heteroskedasticity are reported in Appendix~A.

We consider the design with and without exogenous controls. Without
controls, the observed instruments and structural model are
\[
  \mathbf{z}_t=\mathbf{d}_t,\qquad x_t=x_t^\circ,\qquad
  y_t=\beta x_t+\varepsilon_t.
\]
With controls, we generate an independent stationary AR(1) process
$C_t=0.5C_{t-1}+\sqrt{0.75}\,\omega_t$, where $C_1\sim N(0,1)$ and
$\omega_t\overset{\mathrm{i.i.d.}}{\sim}N(0,1)$ is independent of the
other innovations. We include an intercept and $C_t$ as controls and
allow $C_t$ to enter the observed instruments and endogenous regressor:
\begin{equation*}
\begin{aligned}
  \mathbf{w}_t&=(1,C_t)^\top,
  &\boldsymbol{\delta}&=(1,0.5)^\top,\\
  \mathbf{z}_t&=\mathbf{d}_t+\boldsymbol{\ell} C_t,
  &\ell_j&=0.5\,\mathbb{I}\{j\leq5\},\\
  x_t&=x_t^\circ+0.5C_t,
  &y_t&=\beta x_t+\mathbf{w}_t^\top\boldsymbol{\delta}+\varepsilon_t.
\end{aligned}
\label{eq:study2_controls}
\end{equation*}
Here $\boldsymbol{\ell}=(\ell_1,\ldots,\ell_k)^\top$ determines the effects of the
control on the instruments, and $\boldsymbol{\delta}$ contains the unknown nuisance
coefficients. The control is correlated with the observed instruments and
the endogenous regressor but is independent of the structural disturbance.

We set $T=400$, $k\in\{200,800\}$, and $\beta=1+\Delta$, where
$\Delta\in\{-1,-0.75,\ldots,1\}$. The null corresponds to $\Delta=0$.
All tests use nominal level $\alpha=0.10$, with 1,000 Monte Carlo
replications per configuration. KMSS uses the AR(1) pilot bandwidth
projected onto
$[\max\{1,T^{1/5}/2\},\min\{T/2,2T^{1/5}\}]$ and 1,000 Gaussian
multiplier draws, residualizing both the instruments and the null residual
when controls are present. The Sup Score test of \citet{Dovi2025} uses
blocks of length $m_T=\lfloor T^{1/3}\rfloor+1=8$ and the critical value
$1.1\Phi^{-1}\{1-\alpha/(2k)\}$, concentrating out the nuisance
coefficients when applicable. Factor AR selects up to ten factors using
the $IC_{p1}$ criterion of \citet{BaiNg2002} and employs a four-lag
Bartlett HAC estimator. With controls, it augments the factor instruments
with $\mathbf{w}_t$ and maximizes the joint-test $p$-value over
$\boldsymbol{\delta}\in\{-1,-0.9,\ldots,2\}^2$, using a
$\chi^2_{\widehat r+2}$ reference distribution.

Table~\ref{tab:study2_size} reports null rejection frequencies. KMSS is
close to the nominal level across both instrument dimensions, whereas Sup
Score is substantially conservative. Factor AR is close to the nominal
level without controls but becomes conservative when nuisance coefficients
are projected out.

\begin{table}[!t]
 \centering
 \small
 \caption{Null rejection frequencies in Section 6.2. The nominal level is
 $0.10$. The two values of
 $\mu_{\mathrm{FS}}^2$ yield identical null rejection frequencies.}
 \label{tab:study2_size}
 \begin{tabular}{lcrrr}
 \toprule
 Controls & $k$ & KMSS & Sup Score & Factor AR\\
 \midrule
 No  & 200 & 0.081 & 0.004 & 0.097\\
 No  & 800 & 0.105 & 0.002 & 0.103\\
 Yes & 200 & 0.093 & 0.003 & 0.021\\
 Yes & 800 & 0.104 & 0.002 & 0.013\\
 \bottomrule
 \end{tabular}
\end{table}

\begin{figure}[!t]
    \centering
    \includegraphics[
        width=0.9\linewidth,
        height=0.55\textheight,
        keepaspectratio
    ]{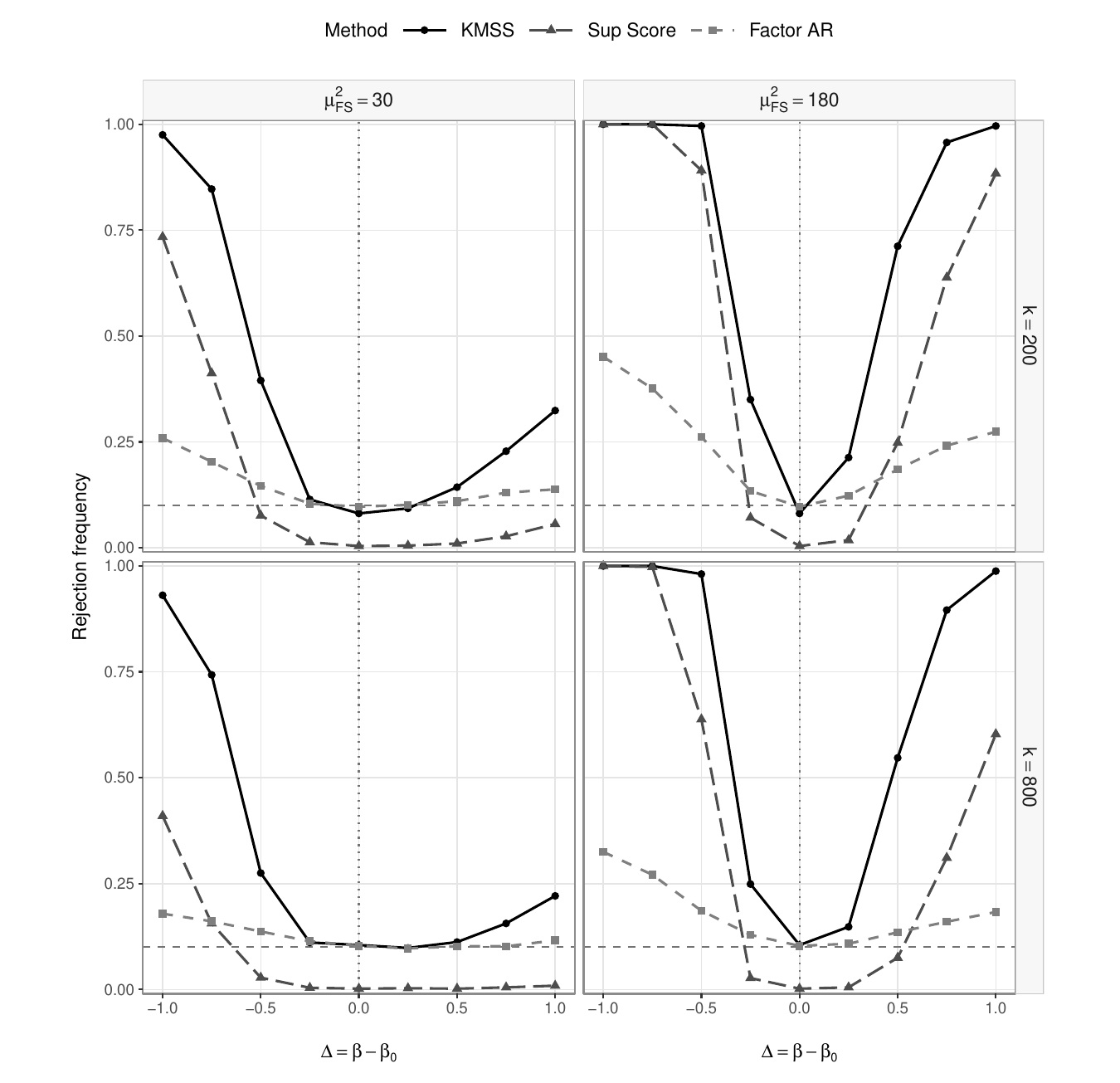}
    \caption{Rejection frequencies without controls.
    Rows correspond to \(k=200\) and \(k=800\), and columns to
    $\mu_{\mathrm{FS}}^2=30$ and $\mu_{\mathrm{FS}}^2=180$, respectively.
    Reference lines indicate the nominal 10\% level
    and the null value $\Delta=0$.}
    \label{fig:study2_nocontrol_800}
\end{figure}

\begin{figure}[!t]
    \centering
    \includegraphics[
        width=0.9\linewidth,
        height=0.55\textheight,
        keepaspectratio
    ]{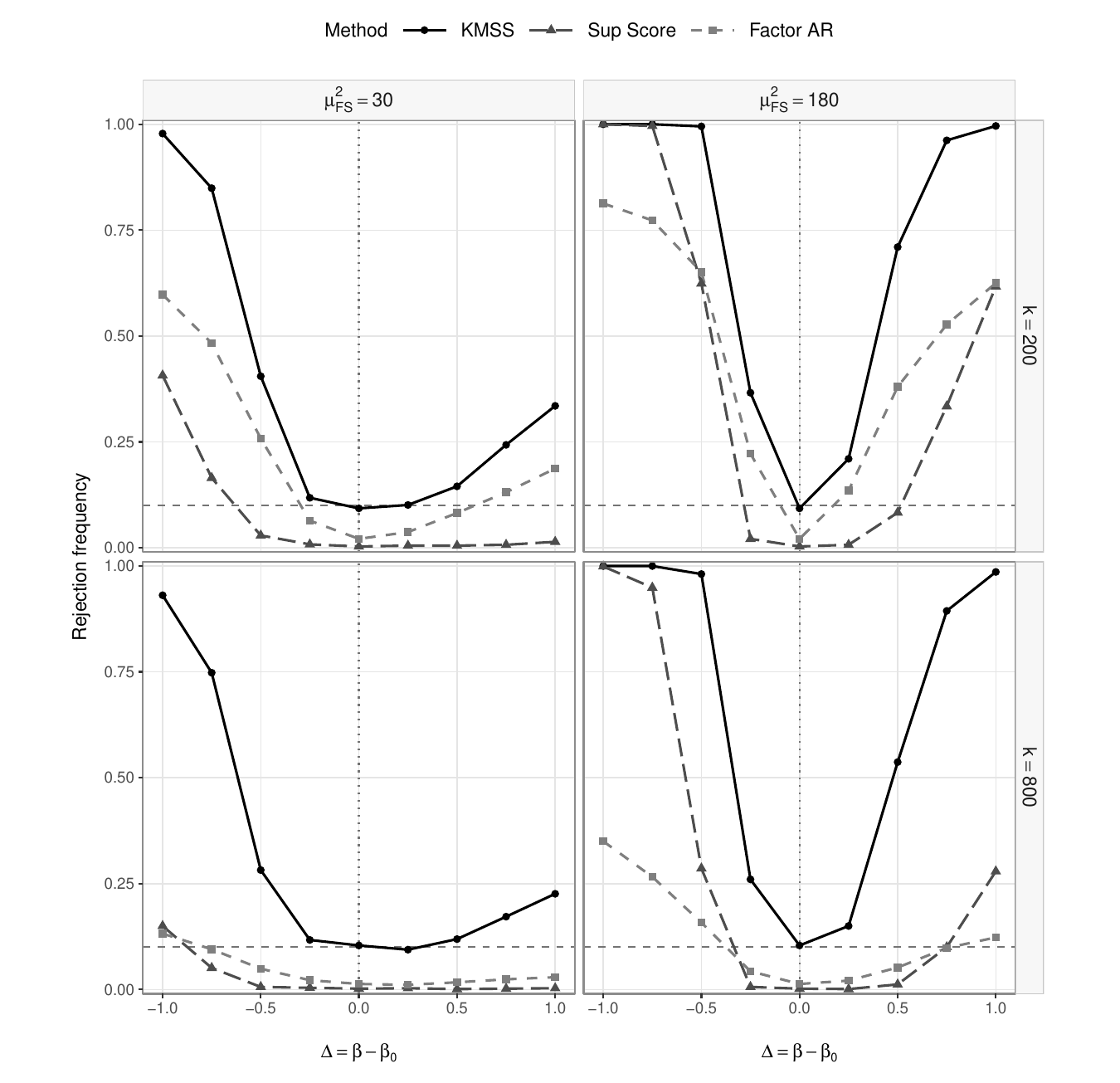}
    \caption{Rejection frequencies with an unknown intercept
    and an AR(1) control.
    Rows correspond to \(k=200\) and \(k=800\), and columns to
    $\mu_{\mathrm{FS}}^2=30$ and $\mu_{\mathrm{FS}}^2=180$, respectively.
    Reference lines indicate the nominal 10\% level
    and the null value $\Delta=0$.}
    \label{fig:study2_controls_800}
\end{figure}

Figures~\ref{fig:study2_nocontrol_800} and~\ref{fig:study2_controls_800}
report rejection frequencies for $k \in \{200, 800\}$, without and with controls,
respectively. KMSS has higher rejection frequencies than the competing
tests across most alternatives, with markedly higher power under stronger
first-stage identification. Sup Score also gains power as instrument
strength increases, particularly against negative alternatives, while
Factor AR exhibits relatively limited power in this nonfactor design.
With controls, KMSS retains a similar power profile, whereas Sup Score generally rejects less frequently.
The effect on Factor AR differs across instrument dimensions: its power is generally lower for $k=800$, but is higher for $k=200$.

\FloatBarrier

\section{Empirical application}\label{section_7}

We apply the proposed KMSS test to the U.S. NKPC. Under rational-expectations moment
restrictions, lagged macroeconomic indicators provide a large pool of
candidate instruments, although many are weak predictors of inflation.
Using only a small set may discard identifying information, while selecting
instruments by their sample correlations with endogenous regressors can
affect inference. We therefore use a prespecified macroeconomic instrument
panel without imposing a reduced-form model on the broader economy, and
compare KMSS with the Sup Score test of \citet{Dovi2025} and the factor-based
Anderson--Rubin (Factor AR) test of \citet{kapetanios2016factor}.

\subsection{Data and specification}\label{section_7.1}

We use the unrestricted semistructural NKPC considered by \citet{Dovi2025}. Under rational expectations,
the model is
\[
  \pi_t=C+\gamma\mathbb E_t(\pi_{t+1})
       +\lambda s_t+\gamma_b\pi_{t-1}+u_t,
\]
where $\pi_t$ is quarterly inflation, $s_t$ is a forcing variable
proxied by the nonfarm-business labor share, and
$\mathbb E_t(\cdot)$ denotes expectation conditional on information
available at time $t$. The coefficients $\gamma$ and $\gamma_b$
capture forward- and backward-looking inflation dynamics,
respectively, while $\lambda$ is the coefficient on the forcing
variable and $C$ is an intercept. Replacing expected future
inflation with its realization yields the IV regression
\begin{equation*}\label{eq:emp_nkpc}
  \pi_t=C+\gamma\pi_{t+1}+\lambda s_t
       +\gamma_b\pi_{t-1}+\varepsilon_t,
\end{equation*}
where
$
  \varepsilon_t=u_t-\gamma\{\pi_{t+1}-\mathbb E_t(\pi_{t+1})\}.
$
The error $\varepsilon_t$ therefore includes both the structural
shock $u_t$ and the inflation forecast error. Under rational
expectations and $\mathbb E_{t-1}(u_t)=0$, the composite error is
orthogonal to variables predetermined at time $t-1$, motivating
the use of lagged macroeconomic instruments. We conduct joint
inference on $\boldsymbol{\beta}=(\gamma,\lambda)^\top$, treating the intercept
and lagged-inflation coefficient as nuisance parameters, without
imposing $\gamma+\gamma_b=1$. In the notation of Section~\ref{section_2},
$y_t=\pi_t$, $\mathbf{x}_t=(\pi_{t+1},s_t)^\top$,
$\mathbf{w}_t=(1,\pi_{t-1})^\top$, and $\boldsymbol{\delta}=(C,\gamma_b)^\top$.

We construct the structural variables from the April 30, 2020
ALFRED vintages of the GDP implicit price deflator (GDPDEF) and
the nonfarm-business labor-share index (PRS85006173).
Let $P_t$ and $S_t$ denote the respective index levels, both
reported with 2012 equal to 100. We define
\begin{equation}\label{eq:emp_variables}
  \pi_t=100\log\!\left(\frac{P_t}{P_{t-1}}\right),
  \qquad
  s_t=0.123\times100\log\!\left(\frac{S_t}{100}\right).
\end{equation}
Thus, $\pi_t$ measures quarterly GDP-deflator inflation in
approximately percentage points, whereas $s_t$ is a scaled log
labor-share index relative to its 2012 base. The factor $0.123$
follows the scaling used by \citet{Dovi2025}.

To construct the excluded instruments, we use the April 2020
vintage of FRED-QD \citep{McCrackenNg2021}, which provides a
broad set of quarterly macroeconomic indicators. We apply the
series-specific FRED-QD transformations, mark observations more
than ten interquartile ranges from their full-history median as
missing, and retain series with no missing observations and
nonzero variance over 1990Q1--2019Q4. This leaves 232 indicators,
denoted by $\mathbf{l}_t=(l_{t1},\ldots,l_{t,232})^\top$. The 120-quarter
source panel also contains the constructed $\pi_t$ and $s_t$.
For each series
$a_t\in\{\pi_t,s_t,l_{t1},\ldots,l_{t,232}\}$, write
$
  \widetilde a_t={(a_t-\bar a)}/{\widehat\sigma_a},
$
where $\bar a$ and $\widehat\sigma_a$ are its mean and standard
deviation over the 120-quarter source panel. Only the instrument
variables are standardized; the variables in the structural
regression retain the definitions in \eqref{eq:emp_variables}.

We use two lags of each macroeconomic indicator, two lags of the
labor-share variable, and the second lag of inflation. The excluded
instrument vector is
\[
  \mathbf{z}_t=\bigl(\widetilde\pi_{t-2},
             \widetilde s_{t-1},
             \widetilde s_{t-2},
             \widetilde{\mathbf{l}}_{t-1}^\top,
             \widetilde{\mathbf{l}}_{t-2}^\top\bigr)^\top
      \in\mathbb R^{467}.
\]
The first lag of inflation and the intercept enter the controls
$\mathbf{w}_t$ and are not counted among the excluded instruments.
Hence, $k=1+2+2(232)=467$. The two instrument lags remove the
first two quarters of the source panel, and the lead $\pi_{t+1}$
removes the last. The final estimation sample contains $T=117$
observations from 1990Q3 to 2019Q3.

\subsection{Joint confidence sets}\label{section_7.2}

We obtain 90\% and 95\% joint confidence sets by inverting each test on a
common grid of $\gamma\in[-2,3]$ with spacing $0.05$ and
$\lambda\in[-0.4,0.4]$ with spacing $0.01$, comprising 8,181 parameter
pairs. KMSS uses the QS kernel and the AR(1) pilot
bandwidth of Section~\ref{section_2}, with 2000 Gaussian multiplier draws. We residualize both the
instruments and the null-imposed
outcome on $\mathbf{w}_t$.
Sup Score uses the critical value of \citet{Dovi2025} with $c=1.1$
and 29 complete blocks of length four, concentrating out the nuisance
coefficients under each null. Factor AR selects eight principal components
using the $IC_{p1}$ criterion of \citet{BaiNg2002} and employs a four-lag
Bartlett HAC estimator. Its factor instruments are augmented by $\mathbf{w}_t$;
the joint-test $p$-value is maximized over
$\boldsymbol{\delta}\in\{-1,-0.9,\ldots,2\}^2$ using a $\chi^2_{10}$ reference
distribution.

\begin{figure}[htbp]
 \centering
 \includegraphics[width=\linewidth]{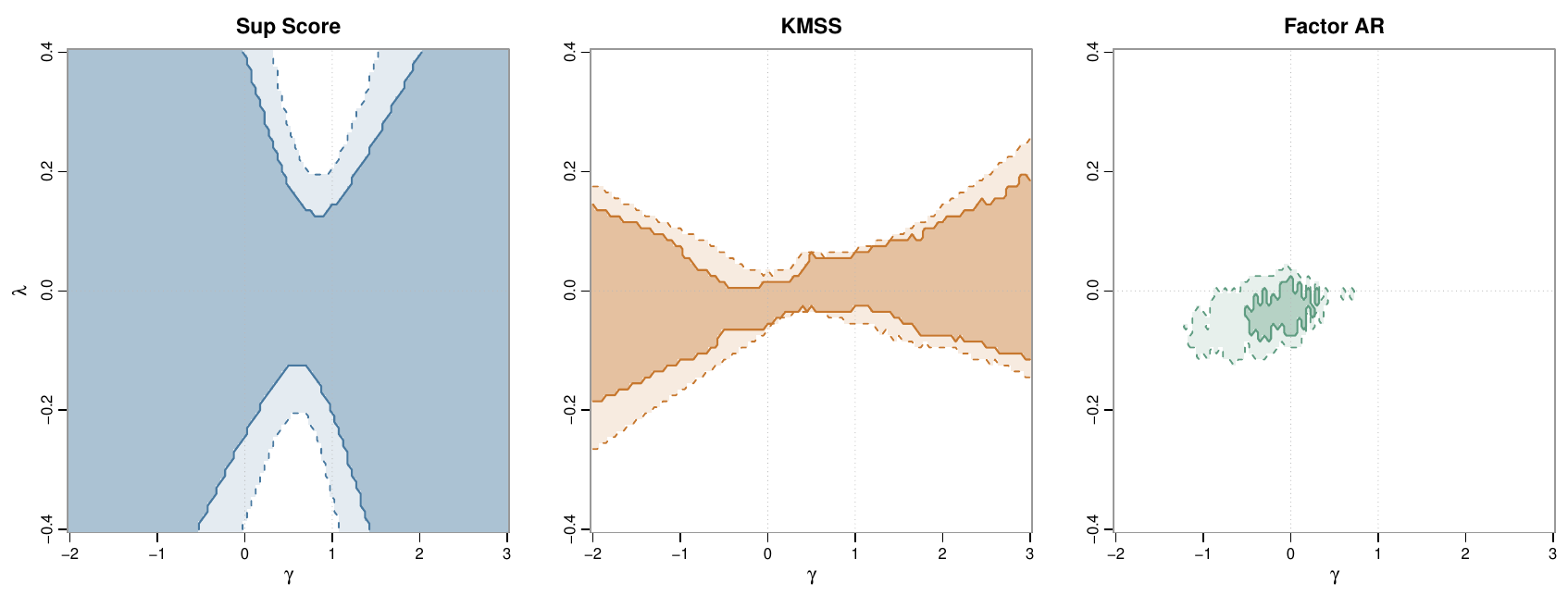}
 \caption{Joint confidence sets for $(\gamma,\lambda)$ in the semistructural
 NKPC. Dark and light shading denote 90\% and 95\% acceptance,
 respectively. All methods use the same parameter grid.}
 \label{fig:emp_main}
\end{figure}

Figure~\ref{fig:emp_main} shows the joint confidence sets, and
Table~\ref{tab:emp_area} summarizes their sizes on the prespecified grid.
At the 95\% level, KMSS accepts 2,287 parameter pairs, compared with 7,556
for Sup Score.
The corresponding approximate accepted areas within the
search rectangle are 1.12 and 3.70. The KMSS acceptance set is contained
in the Sup Score acceptance set at both confidence levels on this grid.
Factor AR yields a smaller, differently located region; its acceptance
set is not nested within KMSS, with 32 parameter pairs accepted only by
Factor AR at the 95\% level.
The difference between KMSS and Sup Score is particularly apparent in the
labor-share coefficient. Table~\ref{tab:emp_slices} shows that KMSS admits
substantially narrower ranges of $\lambda$ at selected values of $\gamma$.
Nevertheless, both tests accept $\lambda=0$ for every $\gamma$ on the grid,
and their 95\% confidence sets extend to both endpoints of the searched
$\gamma$ range. Thus, the narrower KMSS region provides greater discrimination
for the labor-share slope without resolving the substantial uncertainty
about the forward-looking inflation coefficient.

\begin{table}[htbp]
 \centering\small
 \caption{Joint confidence sets on the common structural-parameter grid.}
 \label{tab:emp_area}
 \begin{tabular}{lrrrr}
 \toprule
 & \multicolumn{2}{c}{90\% joint set} & \multicolumn{2}{c}{95\% joint set}\\
 Method & Points & Share (\%) & Points & Share (\%)\\
 \midrule
 Sup Score & 6,830 & 83.49 & 7,556 & 92.36\\
 KMSS & 1,680 & 20.54 & 2,287 & 27.96\\
 Factor AR & 94 & 1.15 & 322 & 3.94\\
 \bottomrule
 \end{tabular}
 \par\smallskip
 {\footnotesize Notes: Shares are percentages of the 8,181 grid points.}
\end{table}

\begin{table}[htbp]
 \centering\small
 \caption{Accepted labor-share slopes at selected values of $\gamma$,
 95\% joint confidence sets.}
 \label{tab:emp_slices}
 \begin{tabular}{ccc}
 \toprule
 Fixed $\gamma$ & Sup Score & KMSS\\
 \midrule
 $0$   & $[-0.38,\ 0.40]$ & $[-0.06,\ 0.03]$\\
 $0.5$ & $[-0.21,\ 0.27]$ & $[-0.03,\ 0.06]$\\
 $1$   & $[-0.34,\ 0.20]$ & $[-0.05,\ 0.06]$\\
 \bottomrule
 \end{tabular}
 \par\smallskip
 {\footnotesize Notes: Each interval gives the minimum and maximum
 accepted grid values of $\lambda$ at the indicated $\gamma$.}
\end{table}

\subsection{Instruments driving the test statistics}
\label{section_7.3}

\begin{figure}[htbp]
  \centering
  \includegraphics[width=\linewidth]
  {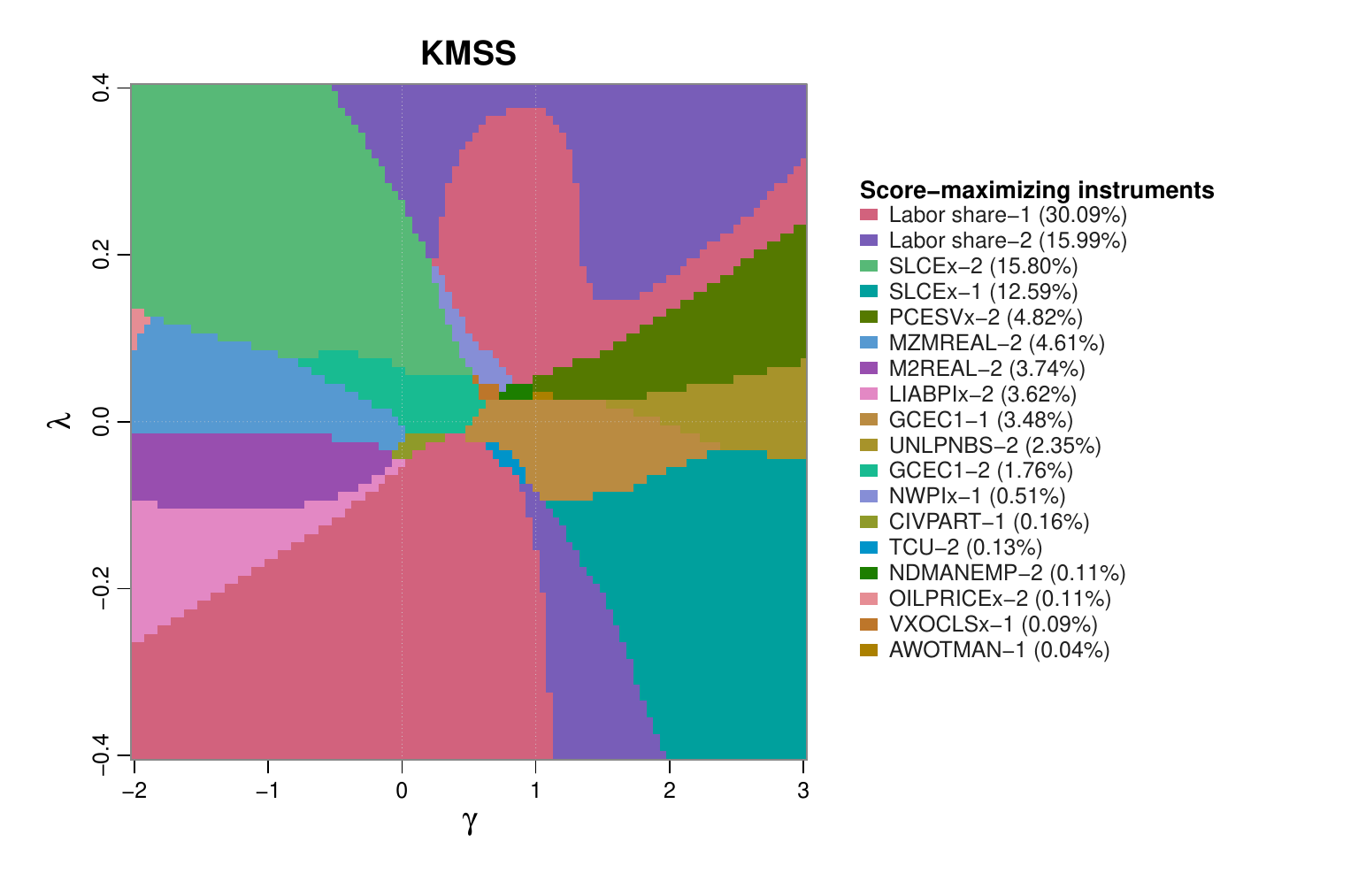}
  \caption{Score-maximizing instruments for KMSS.}
  \label{fig:emp_drivers_kmss}
\end{figure}

\begin{figure}[htbp]
  \centering
  \includegraphics[width=\linewidth]
  {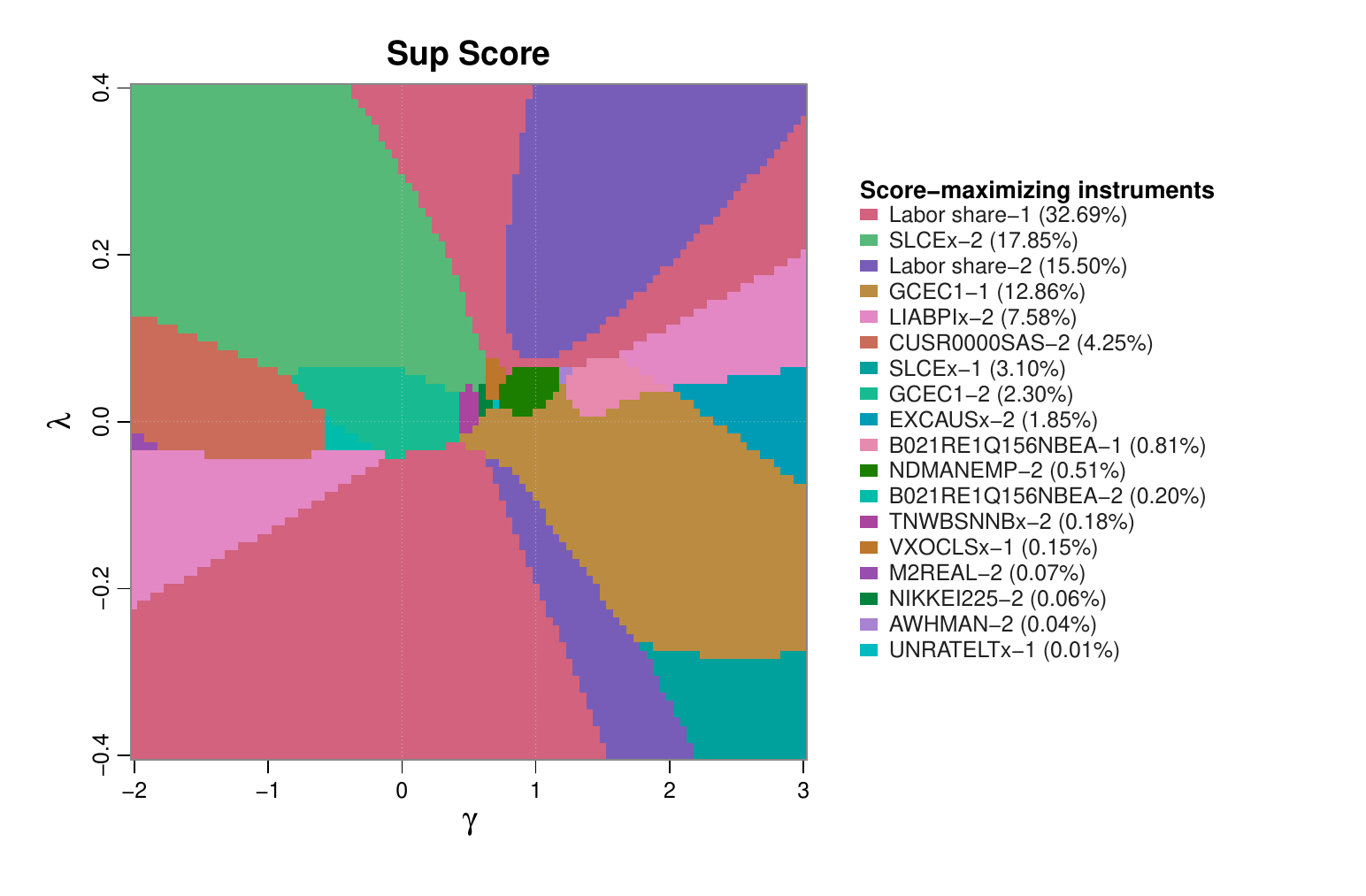}
  \caption{Score-maximizing instruments for Sup Score.}
  \label{fig:emp_drivers_sup_score}
\end{figure}

For each of the 8,181 parameter pairs $(\gamma,\lambda)$, we record
the instrument attaining the largest absolute coordinatewise score
for KMSS and Sup Score, respectively.
Figures~\ref{fig:emp_drivers_kmss} and~\ref{fig:emp_drivers_sup_score}
display the maximizing instruments across the parameter space.
The percentages in the legends indicate how frequently each
instrument attains the maximum over the full grid.

Both methods frequently attain their maxima at the first two lags
of labor share and the second lag of real state and local government
consumption expenditures (SLCEx). For KMSS, the first lag of SLCEx
and the second lags of several monetary aggregates, including MZMREAL
and M2REAL, are more prominent. In contrast, Sup Score more frequently
attains its maximum at the first lag of real government consumption
and gross investment (GCEC1) and the second lag of household liabilities
relative to disposable income (LIABPIx).
These results highlight differences in the instrument coordinates
that dominate the two test statistics across the parameter space.

\section{Conclusion}\label{section_8}
This paper develops a Kernel Multiplier Sup-Score (KMSS) test for weak-identification-robust inference in linear time-series IV models with potentially high-dimensional instruments. The test employs a kernel-based dependent Gaussian multiplier bootstrap to approximate the joint distribution of studentized moment sums, allowing the critical value to account for serial dependence and correlations across instruments. By retaining the full set of instrument-specific moment conditions, the procedure can reduce the conservatism of marginal-tail approaches without requiring instrument selection or dimension reduction. To accommodate exogenous controls, we derive a control-adjusted influence-score representation that accounts for the effects of estimating their coefficients. We establish asymptotically exact size for the same testing procedure under both fixed and growing instrument dimensions, including cases with more instruments than observations, while allowing for data-driven bandwidth selection. The test is also consistent against alternatives where at least one control-adjusted moment carries a sufficiently strong signal.

\clearpage
\bibliography{refe}

\end{document}